\documentclass[fleqn,usenatbib]{mnras}

\usepackage{newtxtext,newtxmath}

\usepackage[T1]{fontenc}

\DeclareRobustCommand{\VAN}[3]{#2}
\let\VANthebibliography\thebibliography
\def\thebibliography{\DeclareRobustCommand{\VAN}[3]{##3}\VANthebibliography}

\usepackage{graphicx}	
\usepackage{amsmath}	
\usepackage{bm}
\usepackage[normalem]{ulem}
\usepackage{booktabs}
\title[Hydrodynamic model for glitches in NSs]{Superfluid hydrodynamic model for glitches in neutron star crusts}

\author[C. Perkins et al.]{
Charlie Perkins,$^{1}$\thanks{E-mail: c.perkins2@newcastle.ac.uk}
Toby Wood,$^{1}$
and Andrei Igoshev$^{1}$\thanks{E-mail: andrei.igoshev@newcastle.ac.uk}
\\
$^{1}$School of Mathematics, Statistics and Physics, Newcastle University, Newcastle upon Tyne,  NE1 7RU,  UK
}

\date{Accepted XXX. Received YYY; in original form ZZZ}

\pubyear{\the\year{}}

\begin{document}
\label{firstpage}
\pagerange{\pageref{firstpage}--\pageref{lastpage}}
\maketitle

\begin{abstract}
Neutron stars are known for their stable rotation. Nevertheless, in many of these objects,
the long-term
spin down is
punctuated by sudden sporadic decreases 
in the rotation 
period known as timing glitches.
These glitches arise when angular momentum is transferred from 
neutron superfluid to the star's solid crust.
Here, we present 
a two-dimensional hydrodynamic model
that self-consistently describes multiple glitches,
which are triggered by shear instability in the neutron superfluid,
and the subsequent recovery.
The model solves 
two coupled reaction-diffusion-advection equations 
for the free and pinned components 
of the neutron vorticity in the crust.
The fraction of pinned vorticity depends non-linearly on the local Magnus forces.
We 
identify 
two qualitatively different glitching regimes,
depending on the rates of vortex pinning and diffusion in the crust.
In the first regime, large step-like glitches occur quasi-periodically; 
in the second regime, glitches are typically smaller in amplitude and more irregular. 
In all regimes, the 
glitches are chaotic and neither time- nor slip-predictable.
We show that our hydrodynamic model produces qualitatively similar dynamics to that seen in recent Gross--Pitaevskii and point-vortex simulations,
and provides a means to upscale these results to model the entire crust.
\end{abstract}

\begin{keywords}
stars: neutron -- pulsars: general -- hydrodynamics -- methods: numerical -- instabilities
\end{keywords}



\section{Introduction}
\label{sec:intro}

The spin periods of many neutron stars (NSs) have been measured to high accuracy,
by timing the pulses of beamed electromagnetic radiation they emit.
The majority of isolated NSs act as precise stellar clocks \citep{Bailes2024JPhCS} owing to their exceptionally steady rotation, which in some cases is more regular than even an atomic clock \citep{Lorimer2012book}. However, some NSs exhibit sporadic irregularities in their spin periods,
called ``glitches'',
in which the rotation rate suddenly changes.
The first such glitch was observed for the Vela pulsar \citep{RadhakrishnanManchester1969Natur,Reichley1969Natur},
and subsequently more than 600 glitches have been recorded in the ATNF pulsar catalogue\footnote{https://www.atnf.csiro.au/research/pulsar/psrcat} v. 2.7.0 \citep{atnf}; see also the Jodrell
Bank Observatory  catalogue\footnote{https://www.jb.man.ac.uk/pulsar/glitches.html} \citep{Espinoza2011MNRAS}.

Nearly all glitches correspond to an increase in the rotation rate
(measured by earlier arrival of the emission pulse),
with ``anti-glitches'' being far more rare \citep{Archibald2013Natur,Mus2014MNRAS}.
In between glitches, the star is gradually spun down by a combination of electromagnetic radiation
and the torque exerted by the stellar wind on the magnetosphere \citep{Lyne-etal10}.
A typical glitch has a very short rise time \citep[generally unresolved, but constrained to be $\leq 12.6$\,s for the Vela pulsar,][]{Ashton2019NatAs},
followed by a longer period of recovery,
during which the spin-down rate returns to its previous value
\citep[e.g.][]{Yu-etal13}.

The rapid rise and slow recovery times (the latter typically measured in weeks)
indicate that the star contains a reservoir of angular momentum that is only loosely coupled to the rest of the star, and therefore does not spin down at the same rate.
This reservoir is believed to be neutron superfluid within the star
\citep{AndersonItoh1975Natur},
which forms through the condensation of neutron Cooper pairs once the proto-neutron star cools below the critical temperature for neutron superfluidity
\citep[$\sim10^{9}$\,K,][]{Migdal1959NucPh,Baym1969Natur}.
The electromagnetic torque,
which is responsible for spinning down the star,
acts directly on its electrically conducting components,
including its solid outer crust
(an ionic lattice with a thickness of $\approx 1$\,km),
but not on the neutron superfluid.
Thus, over time a
rotational lag develops between the crust and the superfluid.
Glitches occur when part of this excess superfluid angular momentum is suddenly transferred to the crust.

Within the neutron superfluid, rotation is quantised into discrete, microscopic vortices,
each possessing a quantum of circulation
$\omega_0 = h/(2m_\text{n}) \approx 2\times 10^{-3}$\,cm$^2$\,s$^{-1}$,
where $h$ is Planck's constant and $2m_\text{n}$ is the mass of a neutron Cooper pair.
A star with a rotation period $P \sim 1$\,s
and a radius $R \sim 10$\,km
will therefore contain at least
$(2\pi R)^2/(P\omega_0) \sim 10^{16}$ such vortices.
These vortices can become pinned to impurities in the deeper layers of the crust,
analogously to the pinning of vortices in type-II superconductors \citep{AndersonItoh1975Natur} and in liquid helium \citep{tilley2019superfluidity},
preventing the superfluid from spinning down.
In this picture, a glitch occurs when many ($10^{7}$--$10^{16}$) vortices suddenly unpin,
and the glitch recovery occurs as these vortices subsequently repin
(or reach the boundary of the superfluid region, where they are annihilated).
The observed magnitude of glitches is generally consistent with the hypothesis that only the superfluid located within the crust is involved in the glitch process,
although the largest glitches detected may require part of the core superfluid to also be involved \citep{Andersson2012PhRvL}, see also recent calculations by \cite{Almirante2025PhRvL,Almirante2026Parti,Chamel2026arXiv}.

Several theories have been proposed for what triggers a glitch,
including starquakes, vortex avalanches,
large-scale variations in pinning strength,
and various hydrodynamic instabilities.
We briefly outline each of these theories below
\citep[see][for a more thorough review]{HaskellMelatos2015IJMPD}.

In the starquake picture,
elastic stresses accumulate in the crust
due to both the changing centrifugal potential
\citep{Ruderman1970}
and the
Magnus forces acting on the pinned vortices
\citep{AndersonItoh1975Natur,Ruderman1976ApJ}.
Once the yield stress of the crust is exceeded,
the crust undergoes a sudden plastic deformation,
allowing the vortices to move outward.
However, it is difficult to reconcile this picture with the slow glitch recovery dynamics seen in most cases.

In the vortex avalanche picture,
the gradual accumulation of Magnus forces on the pinned vortices leads to a state of self-organised criticality,
in which a single vortex unpinning can potentially trigger a cascade of further unpinning events.
According to this theory, glitches are essentially random events,
with magnitudes and waiting times that have power-law and exponential probability distributions, respectively
\citep{Melatos2008ApJ}.

In the ``snowplough'' model, proposed by \citet{Pizzochero2011ApJ},
vortices accumulate in regions where pinning is most effective, and a glitch occurs when even these regions cannot hold any more vortices.
This model implies a deterministic, quasi-periodic glitch process, with glitches tending to be localised around the star's equator.    

Finally, various hydrodynamic instabilities
have been proposed as glitch triggers,
including
two-stream instability arising from relative flow and entrainment between neutron and proton superfluids \citep{AnderssonComer2003PhRvL,AnderssonComer2004MNRAS},
Kelvin--Helmholtz instability arising from differential rotation between the neuton superfluid in the crust and core \citep{MastranoMelatos2005MNRAS},
and
instability of inertial $r$-modes arising from mutual friction between the neutron and proton superfluids \citep{GlampedakisAndersson2009PhRvL,AnderssonGlampedakis2013PhRvD}.
In each case, some macroscopic (i.e.~averaged over many individual vortices) quantity
exceeds a critical value,
at which point a collective motion of vortices begins.
A comparison of different instabilities in the two-superfluid system has been presented by \citet{KhomenkoAntonelli2019PhRvD}.

Although the different pictures listed above are usually presented as conceptually distinct,
they may not be mutually exclusive.
In fact, many classical hydrodynamic instabilities have counterparts in superfluids \citep[e.g.][]{BerloffRoberts01,Blaauwgeers2002,Volovik2002,AnderssonComer2004MNRAS,Sasaki2009,Sasaki2010,Stagg2014,Baggaley2018},
a fact that is not surprising given the close analogy between classical, ideal fluids and superfluids on large spatial scales \citep{Madelung1927ZPhy}.
Any dynamical process that leads to instability on macroscopic scales ought therefore to have a physical explanation in terms of the behaviour of individual vortices, and vice versa.
We return to this point at the end of our paper.

Given the range of different theories for the glitch dynamics,
it is unsurprising that many different mathematical models have been developed to describe them.
To date, the majority of models have been zero-dimensional,
meaning that they only seek to describe the average rotation or angular momentum of the star's various components
\citep[e.g.][]{Jahan-Miri2006,Alpar1984,Link2014}.
However, glitches are caused by dynamics that are spatially localised within part of the star,
and so a self-consistent model
(i.e.~one that can meaningfully test the theories listed above)
must include some degree of spatial resolution.

On the smallest physical scales,
i.e.~the scale of individual vortices,
vortex avalanches have been studied using the Gross--Pitaevskii (GP) equation
\citep{WarszawskiMelatos2011MNRAS,Liu2025ApJ}. 
However, owing to computational constraints, such models can only describe a system of tens to hundreds of vortices, even when restricted to two dimensions.
On slightly larger scales, a system of vortices can be described using a point-vortex model \citep[in two dimensions, e.g.][]{Howitt2020, viswanathan2026pulsarglitchespresencevortex} or a vortex-filament model \citep[in three dimensions, e.g.][]{LinkLevin2022ApJ}.
On large scales, i.e.~those comparable to the size of the whole NS,
only a hydrodynamic model is computationally feasible.
In such a model, each fluid element is assumed to contain many discrete vortices, and the model only tracks their averaged momentum and vorticity.

To date, all hydrodynamic superfluid models of neutron stars have been axisymmetric
\citep[e.g.][]{Howitt-etal16,KhomenkoHaskell18,LevinLink2023ApJ,FuentesGraber24}.
None of these models exhibited glitches (unless they were artificially triggered),
so they instead focussed on the dynamics between glitches,
i.e.~stress accumulation and post-glitch relaxation.
In this paper, we introduce a simple but non-axisymmetric model for the neutron superfluid, which also incorporates pinning to the crust.
We show that this model is capable of reproducing glitch dynamics that is qualitatively similar to that seen in previous GP simulations \citep{Liu2025ApJ}.
We show that these glitches are triggered by a shear instability of the unpinned vortices that is analogous to classical barotropic instability;
such instability has not previously been considered in the context of neutron stars.

\section{Model} \label{sec:model}

\subsection{Physical motivation} \label{sec:model-motivation}

Our goal is to formulate a minimal hydrodynamic model for the superfluid dynamics in the inner crust of a neutron star that can be directly compared against earlier microscale and mesoscale simulations.
We begin with the superfluid equation of motion:
\begin{equation}
\frac{\partial \mathbfit{u}_\text{s}}{\partial t} +  \mathbfit{u}_\text{s} \cdot \nabla \mathbfit{u}_\text{s} = -\nabla \mu - \nabla \phi + \rho_\text{s}^{-1} \mathbfit{F}
\label{eq:superf_vel}
\end{equation}
\citep{HallVinen1956RSPSA,Prix2004PhRvD}.
Here, $\mathbfit{u}_\text{s}$ is the superfluid velocity, $\mu$ and $\phi$ are the chemical and gravitational potentials, respectively, $\rho_\text{s}$ is the mass density of the superfluid and $\mathbfit{F}$ represents all other forces per unit volume acting on the superfluid, such as mutual friction and vortex tension.
For simplicity, in equation~\eqref{eq:superf_vel} we have neglected the effect of entrainment between the neutrons and protons \citep[e.g.][]{Prix2004PhRvD},
and so mutual friction represents the only coupling between the superfluid and the crust.

In general, equation~\eqref{eq:superf_vel} should be solved alongside the continuity equation for $\rho_\text{s}$ and an equation of state for $\mu$.
However, we generally expect the superfluid to flow much slower than the speed of sound in the crust,
and so it is appropriate to neglect sound waves and make an anelastic approximation for the superfluid velocity:
\begin{equation}
  \nabla\cdot(\rho_\text{s}\mathbfit{u}_\text{s}) = 0\,.
  \label{eq:anelastic}
\end{equation}
In that case, the density $\rho_\text{s}$ is invariant, and the superfluid dynamics can be described entirely in terms of the (macroscopic) vorticity:
\begin{equation}
  \boldsymbol{\omega} \equiv \nabla \times \mathbfit{u}_\text{s}\,.
  \label{eq:omega}
\end{equation}
For given $\boldsymbol{\omega}$, equations~\eqref{eq:anelastic} and \eqref{eq:omega} can be solved for $\mathbfit{u}_\text{s}$
(subject to appropriate boundary conditions, which we specify below).
We emphasise that $\boldsymbol{\omega}$ here does not represent the microscopic vorticity, which vanishes almost everywhere,
but the average vorticity of a fluid element containing many discrete vortices.
Since each vortex carries a quantum of circulation, $\omega_0$, the macroscopic vorticity is related to the number of vortices by the Onsager--Feynman relation:
\begin{equation}
\boldsymbol{\omega} = \mathbfit{N}_\nu \omega_0. 
\end{equation}
Here, $\mathbfit{N}_\nu$ is the number of vortices per unit perpendicular area.
Our model is therefore valid on any scale that is much larger than the typical separation between vortices, which is of order $|\mathbfit{N}_\nu|^{-1/2} \lesssim 10^{-2}$\,cm for a typical neutron star.

Taking the curl of equation~\eqref{eq:superf_vel},
we obtain an equation for the macroscopic superfluid vorticity:
\begin{equation}
\frac{\partial \boldsymbol{\omega}}{\partial t} = \nabla \times \left( \mathbfit{u}_\text{s} \times \boldsymbol{\omega} + \rho_\text{s}^{-1} \mathbfit{F} \right)\,.
\label{eq:vorticity}
\end{equation}
Since the vortices are topological defects in the superfluid, it follows that $\mathbfit{N}_\nu$, and hence $\boldsymbol{\omega}$, are conserved quantities.
In many previous studies
\citep[e.g.][]{Glampedakis-etal11,LevinLink2023ApJ}
this conservation of vorticity is assumed to take the form
\begin{equation}
\frac{\partial \boldsymbol{\omega}}{\partial t} = \nabla \times \left( \mathbfit{u}_v \times \boldsymbol{\omega} \right)\,,
\label{s:vortex_conservation}
\end{equation}
where $\mathbfit{u}_v$
represents the average vortex velocity.
Consistency with equation~\eqref{eq:vorticity}
then implies that the force $\mathbfit{F}$ has the form
\begin{equation}
\rho_\text{s}^{-1} \mathbfit{F} = (\mathbfit{u}_v - \mathbfit{u}_\text{s}) \times \boldsymbol{\omega}
\label{eq:Magnus}
\end{equation}
(plus an arbitrary conservative force).
Equation~\eqref{eq:Magnus} can be physically interpreted as a net balance of the forces acting on the vortices,
with the net Magnus force on the right-hand side balancing all other forces.
Subject to certain physical assumptions about these forces
\citep[e.g][]{HallVinen1956RSPSA,bekarevich1961,Andersson-etal06}
an expression for $\mathbfit{F}$,
and hence for $\mathbfit{u}_v$,
can be obtained in terms of $\mathbfit{u}_\text{s}$ and the velocities of other components of the star.
However, the presence of pinning sites in the crust complicates this picture in two ways.
First, vortices that are pinned will respond to forces differently than vortices that are free,
and so $\mathbfit{u}_v$
will depend on the local fraction of vortices that are pinned
(which may not be expressible solely in terms of other macroscopic quantities).
Second, vortices may be scattered by pinning sites, so that $\mathbfit{u}_v$ represents only the mean of a broad distribution of individual vortex velocities.
To incorporate these physical effects into our model,
we will introduce separate equations for the ``pinned'' and ``free'' vorticity,
and we will include diffusion of vorticity
that represents the scattering of vortices
\citep[and also processes like vortex creep, e.g.][]{Alpar1984}.
It must also be acknowledged that any numerical model with a finite spatial resolution, $\Delta x$, and time resolution, $\Delta t$, necessarily features numerical dissipation with an effective diffusivity of order $(\Delta x)^2/(\Delta t)$.
In the results that we present later, the spatial resolution is chosen such that this numerical diffusivity is smaller than the diffusivity explicitly included in the model.

We separate the total vorticity into its pinned and free components,
with $\boldsymbol{\omega} = \boldsymbol{\omega}_\text{pin} + \boldsymbol{\omega}_\text{free}$,
whose evolution is described by
\begin{align}
  \frac{\partial\boldsymbol{\omega}_\text{pin}}{\partial t} &= \nabla \times \left( \mathbfit{u}_\text{c} \times \boldsymbol{\omega}_\text{pin}  - \mathcal{D}_\text{pin} \nabla\times\boldsymbol{\omega}_\text{pin}\right) - \Gamma\,,
  \label{eq:pinned_vorticity} \\
  \frac{\partial\boldsymbol{\omega}_\text{free}}{\partial t} &= \nabla \times \left( \mathbfit{u}_\text{s} \times \boldsymbol{\omega}_\text{free}  - \mathcal{D}_\text{free} \nabla\times\boldsymbol{\omega}_\text{free}\right) + \Gamma\,,
  \label{eq:free_vorticity}
\end{align}
where $\mathcal{D}_\text{pin}$ and $\mathcal{D}_\text{free}$ are the diffusivities of pinned and free vortices, respectively,
$\mathbfit{u}_\text{c} = \boldsymbol{\Omega}_\text{c}(t)\times\mathbfit{r}$ is the velocity of the solid crust,
which rotates with angular velocity $\boldsymbol{\Omega}_\text{c}(t)$,
and $\Gamma$ represents the depinning of vortices\footnote{Our definition of $\Gamma$ differs from $\Gamma$ in equation (26) \citet{Antonelli2020MNRAS} by a factor $-1/\|\boldsymbol\omega\|$.}.
We will assume that pinning/depinning occurs at a constant rate $k$, with
\begin{equation}
    \Gamma=k(f\boldsymbol{\omega}-\boldsymbol{\omega_\text{free}}), \label{eqn:pinning-depinning}
\end{equation}
where $f$ represents the equilibrium fraction of free vortices.
The value of $f$ will depend on the distribution of Magnus forces experienced by the vortices within each fluid element, and hence will be a function of $\|\mathbfit{u}_\text{s} - \mathbfit{u}_\text{c}\|/v_\text{crit}$,
where $v_\text{crit}$ is the critical velocity for depinning
\citep[e.g.][]{Antonelli2020MNRAS,Liu2025ApJ}.
(In principle, $f$ should also depend on temperature and on the density of vortices.
However, provided that the density of vortices satisfies $N_v \ll (v_\text{crit}/\omega_0)^2$ we would expect the dependence on density to be negligible).
For physical reasons, we expect $f(\|\mathbfit{u}_\text{s} - \mathbfit{u}_\text{c}\|/v_\text{crit})$ to take the form of a smooth step function,
and we will adopt the empirical formula
\begin{equation}\label{eqn:unpinning-fraction}
    f = \frac{(\|\mathbfit{u}_\text{s}-\mathbfit{u}_\text{c}\|/v_\text{crit})^{9.1}}{1+ (\|\mathbfit{u}_\text{s}-\mathbfit{u}_\text{c}\|/v_\text{crit})^{9.1}}
\end{equation}
obtained by \citet{Antonelli2020MNRAS} from their simulations of an ensemble of separate vortices in a disordered pinning potential.

Equations~\eqref{eq:pinned_vorticity} and \eqref{eq:free_vorticity}
assume that the pinned vortices are locked to the crust,
and the free vortices are locked to the superfluid.
These are two limiting cases of the Schwarz formula for the vortex velocity:
\begin{equation}
  \mathbfit{u}_v = \mathbfit{u}_\text{s} - \alpha\hat{\boldsymbol{\omega}}\times(\mathbfit{u}_\text{s}-\mathbfit{u}_\text{c}) + \alpha'\hat{\boldsymbol{\omega}}\times[\hat{\boldsymbol{\omega}}\times(\mathbfit{u}_\text{s}-\mathbfit{u}_\text{c})]
  \label{eq:Schwarz}
\end{equation}
where $\hat{\boldsymbol{\omega}} \equiv \boldsymbol{\omega}/\|\boldsymbol{\omega}\|$
and the coefficients $\alpha$ and $\alpha'$ parametrize the effects of mutual friction.
We have investigated the effect of replacing $\mathbfit{u}_\text{s}$ in equation~\eqref{eq:free_vorticity} with $\mathbfit{u}_v$ given by equation~\eqref{eq:Schwarz},
and we find that the results we present later are not qualitatively affected,
provided that $\alpha$ and $\alpha'$ are small.

In the asymptotic limit $k\to\infty$, the fraction of free vortices is constrained by equation~\eqref{eqn:pinning-depinning} to be exactly $f$, and in this limit equations~\eqref{eq:pinned_vorticity} and \eqref{eq:free_vorticity} can be replaced by a single equation for the total vorticity \citep{Antonelli2020MNRAS} with $\alpha = 0$ and $\alpha' = 1-f$.
However, the limit $k\to\infty$ may not be realistic for a real neutron star, and in any case we find it more computationally convenient to solve these two equations separately.
Likewise, the values of the diffusivities $\mathcal{D}_\text{pin}$ and $\mathcal{D}_\text{free}$ are not well constrained for neutron stars,
and in principle should depend on the details of the pinning landscape,
similar to $f$.
In this study, we will regard $k$, $\mathcal{D}_\text{pin}$ and $\mathcal{D}_\text{free}$ as free parameters,
and determine how our results depend on their values.

\subsection{Reduction to two dimensions} \label{sec:model-system-PDEs}
The primary goal of the present work is to show that a hydrodynamic model can produce qualitatively similar vortex avalanche dynamics to that seen in previous microscale and mesoscale models
\citep{WarszawskiMelatos2011MNRAS,Howitt2020,Liu2025ApJ,viswanathan2026pulsarglitchespresencevortex}.
Since these previous studies were two-dimensional, we will similarly assume that the vortices are all aligned with the rotation axis, which we take to be the $z$-axis.
We will also work in the frame that co-rotates with the crust,
i.e.~the frame with angular velocity $\Omega_\text{c}(t)\mathbfit{e}_z$,
where $\mathbfit{e}_z$ is the unit vector parallel to the rotation axis.

With these simplifications, equations~\eqref{eq:pinned_vorticity} and \eqref{eq:free_vorticity} reduce to a pair of scalar equations:
\begin{align}
    \frac{\partial {\omega}_\text{pin}}{\partial {t}} - \mathcal{D}_\text{pin} \nabla^2\omega_\text{pin} & = -\Gamma\,, \label{eqn:pinned-continuity} \\
    \frac{\partial \omega_\text{free}}{\partial t}-\mathcal{D}_\text{free}\nabla^2\omega_\text{free} &  = \Gamma - \nabla\cdot(\mathbfit{v}\omega_\text{free})\,, \label{eqn:free-continuity}
\end{align}
where we have defined $\mathbfit{v} \equiv \mathbfit{u}_\text{s} - \Omega_\text{c}(t)\mathbfit{e}_z\times\mathbfit{r}$ for brevity.
We also assume a constant superfluid density, $\rho_\text{s}$, so equation~\eqref{eq:anelastic} implies that the fluid is incompressible.
It is convenient to introduce a stream function, $\psi(x,y,t)$, such that the superfluid velocity satisfies $\mathbfit{u}_\text{s}=\nabla\times(\psi\mathbfit{e}_z)$.
By expressing $\mathbfit{u}_\text{s}$ in this way, it is guaranteed to remain solenoidal,
and $\psi$ itself can be calculated from the total vorticity $\omega = \omega_\text{pin} + \omega_\text{free}$ by solving the equation
\begin{equation}
\nabla^2\psi=-\omega.
\label{eqn:vorticity}
\end{equation}

The computational domain is a circle of radius $r = R$, and on the boundary we impose the boundary conditions
\begin{equation} \label{eqn:boundary-conditions}
        \psi=0, \quad\frac{\partial \omega_\text{pin}}{\partial r}=0, \quad \omega_\text{free}=0
        \qquad \mbox{at $r=R$.}
\end{equation}
These conditions impose that there is no flow of superfluid through the boundary, nor diffusion of pinned vortices,
but free vortices are permitted to escape through diffusion. Effectively, these boundary conditions correspond to free vortices being removed when they reach the boundary.
The boundary condition $\omega_\text{free}=0$ is certainly a simplification, since it does not allow for creation of vorticity at the boundary\footnote{Just as in point-vortex and Gross--Pitaevskii models.},
for example, if the superfluid rotates slower than the crust. We return to this point later in Section~\ref{sec:results-regime-III}.

Finally, we must introduce an equation for the spin-down of the crust, $\Omega_\text{c}(t)$.
Following \citeauthor{Liu2025ApJ}, we will simply assume a prescribed, linear behaviour, with
\begin{equation}
  \Omega_\text{c}(t) = \Omega_0 - \dot{\Omega}\, t\,.
  \label{eqn:crust-rotation}
\end{equation}
This is appropriate for modelling a small part of the crust that plays a negligible role in the star's overall angular momentum balance.
In order to scale up the model to the global scale of the star, it would be necessary to simultaneously solve an equation for the angular momentum of the crust, including the angular momentum transferred from the superfluid to the crust \citep[e.g.][]{WarszawskiMelatos2011MNRAS}.

\section{Numerical simulations}


Equations~\eqref{eqn:pinned-continuity}--\eqref{eqn:vorticity}
are made nondimensional using the domain radius, $R$, as the length scale, and $1/\Omega_0$ as the time-scale, where $\Omega_0$ is
the initial angular velocity
of the crust.
We solve the resulting equations in 2D plane-polar coordinates
within a circle of radius $R$, 
using the \verb|Dedalus v3| pseudospectral solver \citep{Burns2020APS}.  
The variables are represented in the code in terms of products of $N_\varphi$ Fourier modes in the azimuthal direction and $N_r$ Jacobi polynomials in the radial direction \citep{Vasil2016JCP}.
In this work, we take $N_\varphi=256$ and $N_r=128$ 
unless stated otherwise.
Linear terms in the prognostic equations~\eqref{eqn:pinned-continuity}
and \eqref{eqn:free-continuity} are treated 
implicitly and non-linear terms are treated 
explicitly. In this case we use a four-stage, third-order accurate implicit-explicit (IMEX) Runge--Kutta scheme. The timestep is set dynamically according to a 
Courant--Friedrichs--Lewy (CFL) condition 
based on the advective velocity, $\mathbfit{v}$,
with a safety factor of $0.2$
and an upper limit of $10^{-1}\,\Omega_0^{-1}$,
and is updated every $10$ timesteps. 
Simulations are typically performed for $t_\text{sim}=5000\,\Omega_0^{-1}$, although the parameter studies presented in Section~\ref{sec:results-parameter-dependence} are run until $t_\text{sim}=1500\,\Omega_0^{-1}$.

Since our goal is to benchmark our model against previous micro- and macro-scale simulations, we adopt values for the model-independent parameters ($\dot\Omega,\,v_\text{crit}$) comparable to those used in such models.
This means that our simulations effectively describe only a small piece 
of a neutron star crust.
Specifically, we set $\dot\Omega=1\times10^{-4}\,\Omega_0^{2}$ and $v_\text{crit}=0.05\,R\Omega_0$
\citep[comparable to the values $\dot\Omega=5\times10^{-4}\,\Omega_0^2$ and $v_\text{crit}=0.07\,R\Omega_0$ used by][]{Liu2025ApJ}.
The value of $v_\text{crit}$ we use is within the range estimated for real neutron stars \citep[see figure 5 from][]{Antonelli2020MNRAS}. The key parameters of our simulations are summarised in Table~\ref{tab:baseline-parameters}.

We initialise each simulation with the superfluid and the crust rotating at the same rate, $\Omega_0$,
and with all vortices pinned,
so that $\omega_\text{pin} = 2\Omega_0$ and $\omega_\text{free} = 0$.
To allow for non-axisymmetric dynamics to develop, we add Gaussian noise to the value of $\omega_\text{pin}$, with an amplitude of $10^{-4}\,\Omega_0$.
Simulations comparing results with different parameters use the same random seed for consistency, but different random seeds are used when generating 
statistical data.

\begin{table}
\centering
\caption{Numerical parameters used in the simulations.}
\label{tab:baseline-parameters}
\begin{tabular}{lccccc}
\hline
Type & $\mathcal{D}_\text{free}$ & $\mathcal{D}_\text{pin}$ & $k$ & $\dot\Omega$ & $v_\text{crit}$ \\
        &  [$R^2\Omega_0$] & [$R^2\Omega_0$] & [$\Omega_0$] & [$\Omega_0^2$] & [$R\Omega_0$] \\
\hline
Default    & $1.0\times10^{-4}$ & $5.0\times10^{-5}$ & $1.00$ & $1\times10^{-4}$ & $0.0500$ \\
Regime I   & $1.0\times10^{-4}$ & $5.0\times10^{-5}$ & $0.50$ & $1\times10^{-4}$ & $0.0500$ \\
Regime II  & $1.0\times10^{-4}$ & $1.0\times10^{-5}$ & $0.50$ & $1\times10^{-4}$ & $0.0500$ \\
Regime III & $1.0\times10^{-4}$ & $5.0\times10^{-5}$ & $0.05$ & $1\times10^{-4}$ & $0.0500$ \\
Large Domain & $1.1\times10^{-5}$ & $5.5\times10^{-6}$ & $1.00$ & $1\times10^{-5}$ & $0.0167$ \\
\hline
\end{tabular}
\end{table}

\begin{figure*}
    \centering
     \includegraphics[width=1\linewidth]{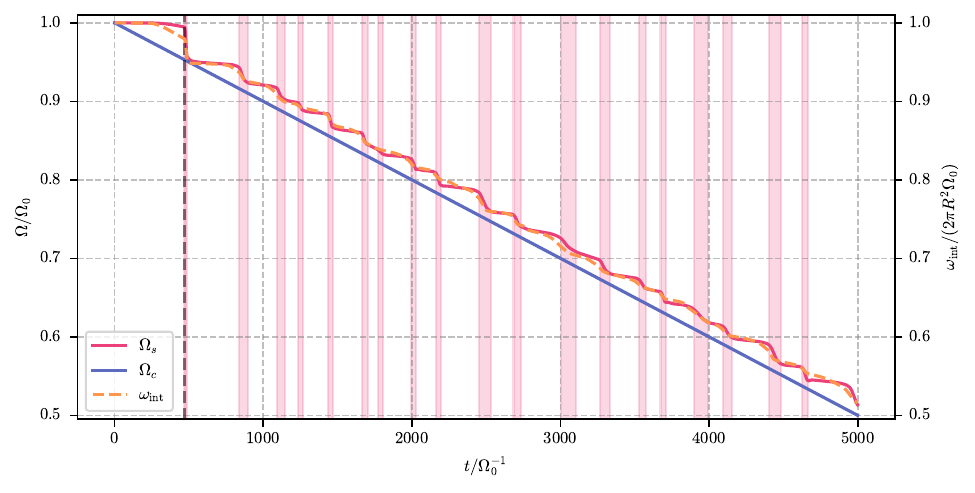}
    \caption{Times series of superfluid rotation ($\Omega_\text{s}$, solid pink), crust rotation ($\Omega_\text{c}$, solid blue), and integrated superfluid vorticity ($\omega_\text{int}$, dashed orange) for the ``default'' simulation (parameters in Table~\ref{tab:baseline-parameters}).
    Glitches, as defined in the text, are highlighted in light pink.
    The initial glitch, at $t=472\,\Omega_0^{-1}$, is marked by a dashed grey line.
    }
    \label{fig:ang-mom-timeseries}
\end{figure*}

\begin{figure*}
    \centering
    \includegraphics[width=1\linewidth]{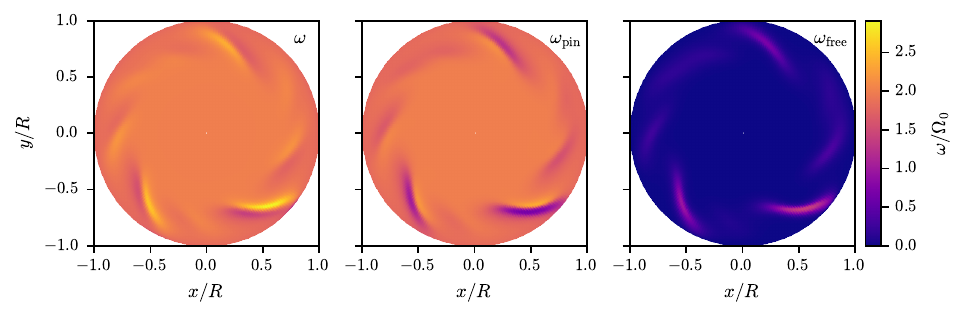}
    \caption{The vorticity distribution at the time of the initial glitch, $t=472\,\Omega_0^{-1}$, for a simulation with the default parameters (see Table~\ref{tab:baseline-parameters}).
    From left to right, the panels show the total vorticity $\omega$, pinned vorticity $\omega_\text{pin}$, and free vorticity $\omega_\text{free}$.
    In each panel, filamentary structures are visible with an approximate eight-fold azimuthal symmetry.
    A movie of this simulation is available in the \href{https://doi.org/10.5281/zenodo.23122108}{Zenodo repository} \citep{perkins_2026_zenodo} and in the online supplementary material.}
    \label{fig:initial-instability}
\end{figure*}

\subsection{Glitch detection and parametrization}\label{sec:glitch-detection}

We detect glitches in our simulations using the time series of the effective angular velocity of the superfluid, defined as
\begin{equation} \label{eqn:sf-effective-rotation-psi}
    \Omega_\text{s} = \frac{4}{\pi R^4}\int \mathrm{d}^2\mathbfit{r}\, \psi.
\end{equation}
Physically, $\Omega_\text{s}$ represents the ratio of the angular momentum of the superfluid to its moment of intertia (see Appendix~\ref{app:angular-momentum}).
We define a glitch to be a time interval 
that starts when $\big\|\frac{\mathrm{d} \Omega_\text{s}}{\mathrm{d} t}\big\|> 1.5\dot\Omega$ and ends when $\big\|\frac{\mathrm{d} \Omega_\text{s}}{\mathrm{d} t}\big\|<\dot\Omega$ with a minimum duration of $t_\text{min}=16\,\Omega_0^{-1}$ and refractory period $t_\text{ref}=32\,\Omega_0^{-1}$. The refractory period is effectively a minimum waiting time between glitches, so glitches that occur sooner than $t_\text{ref}$ are discarded. 
Therefore, a glitch is defined to be a period where 
the superfluid spins down (or up) faster than the solid crust, provided that the minimum duration, refractory period and onset safety conditions are also satisfied.
These constraints are designed to exclude fluctuations in $\Omega_\text{s}$ that often occur in the model immediately after a glitch.
The specific values of $t_\text{min}$ and $t_\text{ref}$ used here were chosen following a visual inspection of glitch duration and waiting times of all the simulations presented in Section~\ref{sec:results}.

We define the following glitch measures. The glitch duration, $t_\text{glitch}$, is the time interval between the start and end of a glitch in $\Omega_\text{s}(t)$. Glitches that are ongoing at the end of a simulation are excluded from the sampling. 
The glitch wait time, $t_\text{wait}$, is the time interval between the end of a glitch and the start of the next. This excludes the time between the start of the simulation and the first glitch, and the end of the last glitch and the end of the simulation.
Finally, the glitch size, $-\Delta \Omega_\text{s}/\Omega_\text{s}$, is the fractional negative change in the superfluid's effective rotation at the start and end of a glitch, relative to the effective rotation at the start of the glitch. We note that this is related to, but not identical to,
the measure of glitch size used in pulsar observations, which is based on the rotation of the crust
\citep[see e.g.][for further discussion]{WarszawskiMelatos2011MNRAS, Antonopoulou2022RPPh}.

\section{Results} \label{sec:results}

\subsection{Multiple glitches} \label{sec:results-repeated-instabilities}

\begin{figure*}
    \centering
    \includegraphics[width=1\linewidth]{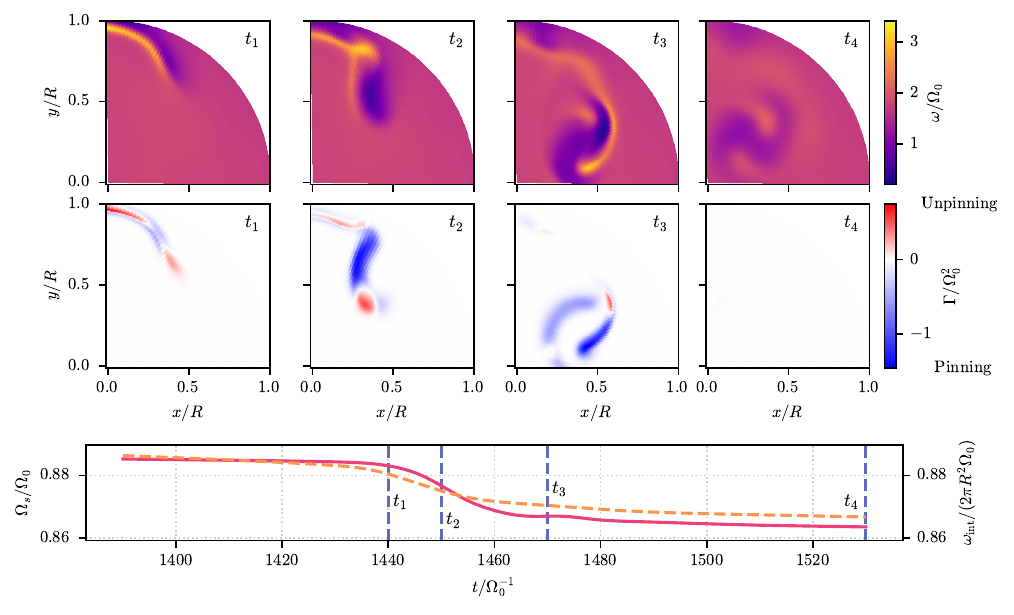}
    \caption{Glitch dynamics in a simulation with default parameters (see Table~\ref{tab:baseline-parameters}).
    \textbf{Top panel:} \emph{Top row} -- snapshots 
    of total vorticity, $\omega$, during a glitch in one quadrant of the domain. Panels $t_1$ through $t_4$ correspond to times just before, during, after, and long after a glitch event, characterised by a step in the superfluid's effective rotation. \emph{Bottom row} -- snapshots 
    of the depinning rate $\Gamma$.
    \textbf{Bottom panel:} Effective rotation of the superfluid over time, $\Omega_\text{s}$, (solid pink), integrated total vorticity, $\omega_\text{int}$, (dashed orange), and vertical markers (dashed blue) corresponding to $t_1$ through $t_4$ above, with $t_1=1440\,\Omega_0^{-1}$, $t_2=1450\,\Omega_0^{-1}$, $t_3=1470\,\Omega_0^{-1}$, and $t_4=1530\,\Omega_0^{-1}$.}
    \label{fig:glitch-progression}
\end{figure*}

We first present results from a representative simulation, which we refer to as the ``default'' case.
This simulation was run up to $t_\text{sim}=5000\,\Omega_0^{-1}$, producing a $50\%$ spin down of the solid crust, i.e.~$t_\text{sim} = 0.5 \,\Omega_0/\dot{\Omega}$.

Figure~\ref{fig:ang-mom-timeseries} presents time series of $\Omega_\text{s}$, $\Omega_\text{c}$ and
the integrated superfluid vorticity, $\omega_\text{int}=\int\mathrm{d}^2\mathbfit{r}\,\omega$.
Both $\Omega_\text{s}$ and $\omega_\text{int}$ exhibit short periods of rapid decline, occurring nearly simultaneously, separated by longer periods of more gentle decline.
Each rapid decrease in $\Omega_\text{s}$ represents a glitch, according to the definition given earlier.
Across the whole simulation, the average glitch size is $-\Delta\Omega_\text{s}/\Omega_\text{s} \approx 10^{-2}$,
the average glitch duration is $t_\text{glitch}\approx50\,\Omega_0^{-1}$,
and the average waiting time is $t_\text{wait}\approx200\,\Omega_0^{-1}$.

The results in Figure~\ref{fig:ang-mom-timeseries} are qualitatively similar to those obtained by \citet{Liu2025ApJ} using a Gross--Pitaevskii model for $\sim600$ vortices.
The glitches they observed were typically somewhat larger,
with shorter durations and waiting times,
which is likely explained by the faster spin-down rate in their simulations.

The first glitch in Figure~\ref{fig:ang-mom-timeseries} is the largest in size and the shortest in duration. 
In Figure~\ref{fig:initial-instability}, we plot the total superfluid 
vorticity, 
$\omega$,
as well as its pinned and free components, $\omega_\text{pin}$ and $\omega_\text{free}$, 
at a time shortly after the start of this glitch.
Filamentary structures can be seen
where vortex depinning has occurred;
there are eight such structures
spaced regularly 
in azimuth. 
We show in Appendix~\ref{app:shear-instability} that these structures likely result from radial gradients in the free vorticity, analogously to barotropic shear instability in a classical fluid.
As we would expect for a linear instability, the structures initially appear with a sinusoidal dependence on the azimuthal angle,
but as they grow in amplitude this rotational symmetry is broken by the non-linearity of the governing equations.

After the initial glitch, the vorticity field is no longer axisymmetric, and so subsequent glitches have a less symmetric structure.
In most cases, there is a single filamentary structure that forms close to the outer boundary.
Figure~\ref{fig:glitch-progression} shows four snapshots during and after a typical glitch, 
at representative times $t_1$ to $t_4$.
At time $t_1$, the growing relative velocity $\mathbfit{v}$ between the superfluid and the crust has caused a small fraction of vortices to depin; these have been advected azimuthally (relative to the crust), forming a ridge in the total vorticity, and a local maximum in the free vorticity.
The latter is the essential condition for a shear instability (see Appendix~\ref{app:shear-instability}).
By time $t_2$, a secondary instability has occurred at the trailing end of this ridge, forming a localised patch of vortex depinning that propagates away from the boundary.
As a result, the ridge bends inwards leaving behind an under-density in the total vorticity, which we will call a vorticity ``void'' for brevity.
This sudden rearrangement of vorticity reduces the total angular momentum of the superfluid, producing a glitch.
After the glitch (time $t_3$) the void continues to propagate inward, and the ridge of excess vorticity swirls clockwise (i.e.~anti-cyclonically) around it,
producing small oscillations in the angular momentum (i.e.~in $\Omega_\text{s}$).
By the time $t_4$ the vortices have all repinned,
leaving behind inhomogeneities in the vorticity that gradually diffuse on a time-scale set by $\mathcal D_\text{pin}$.
This overall picture of vortex dynamics during a glitch,
i.e.~free vorticity circulating around a void that moves radially inwards,
is remarkably similar to the vortex avalanches seen in previous Gross--Pitaevskii and point-vortex models \citep[e.g][]{Liu2025ApJ,Howitt2020}.
For this reason, we believe that our hydrodynamic model is capturing the same avalanche dynamics seen in such models.

\begin{figure*}
    \centering
    \begin{minipage}{0.99\linewidth}
    \includegraphics[width=1\linewidth]{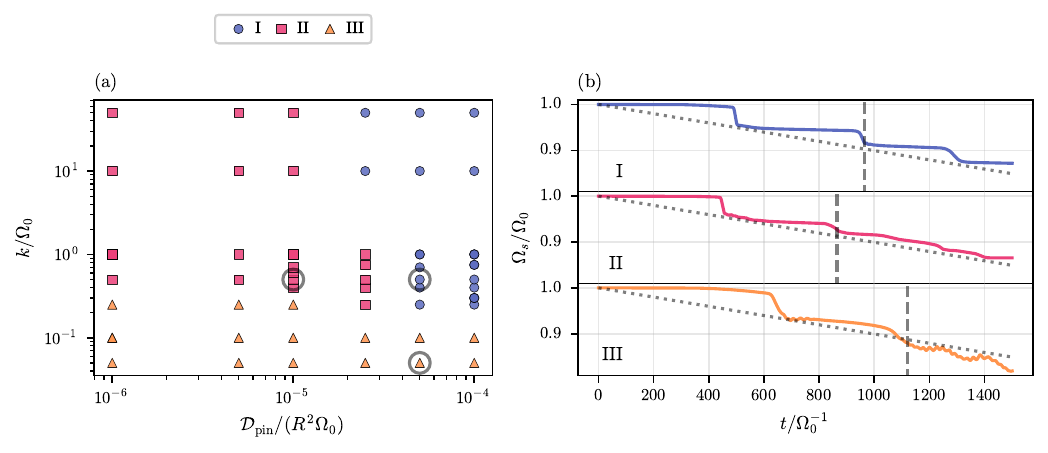}
    \end{minipage}
    \begin{minipage}{0.99\linewidth}
    \includegraphics[width=1\linewidth]{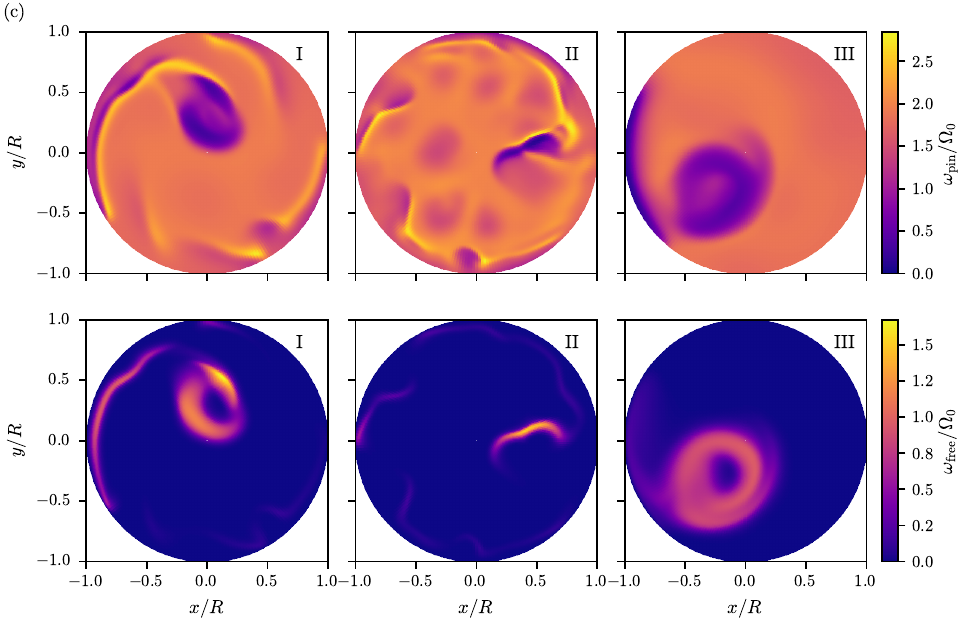}
    \end{minipage}
    \caption{Overview of the parameter space, superfluid rotation, and vorticities, separated by regime.
    Regimes are indicated by the colour/marker: I (blue, circles), II (red, squares) and III (orange, triangles).
    \textbf{Top panel:}
    (a) Parameter space of simulations across $(\mathcal{D}_\text{pin}, k)$.
    Each point represents a simulation with a given $\mathcal D_\text{pin}, k$ and otherwise default parameters (refer to Table~\ref{tab:baseline-parameters}).
    Circled points indicate the representative parameters for each regime (as given in Table~\ref{tab:baseline-parameters}).
    (b) Superfluid rotation, $\Omega_\text{s}$, for the representative simulations (coloured lines),
    and crust rotation, $\Omega_\text{c}$, (dotted line).
    Vertical dashed lines mark the time just after the second glitch in each simulation and are 
    located at I: $965\,\Omega_0^{-1}$; II: $865\,\Omega_0^{-1}$; III: $1120\,\Omega_0^{-1}$.
    \textbf{Lower panel (c):}
    Vorticity fields $\omega_\text{pin}$ (top row) and $\omega_\text{free}$ (bottom row)
    just after the second glitch in each of the representative simulations.
    The timestamp of the vorticities for each column corresponds to the vertical dashed lines in (b).
    Movies of each representative simulation are available in the \href{https://doi.org/10.5281/zenodo.23122108}{Zenodo repository} \citep{perkins_2026_zenodo} and in the online supplementary material.}
    \label{fig:parameter-space}
\end{figure*}

\begin{figure*}
    \centering
    \includegraphics[width=1\linewidth]{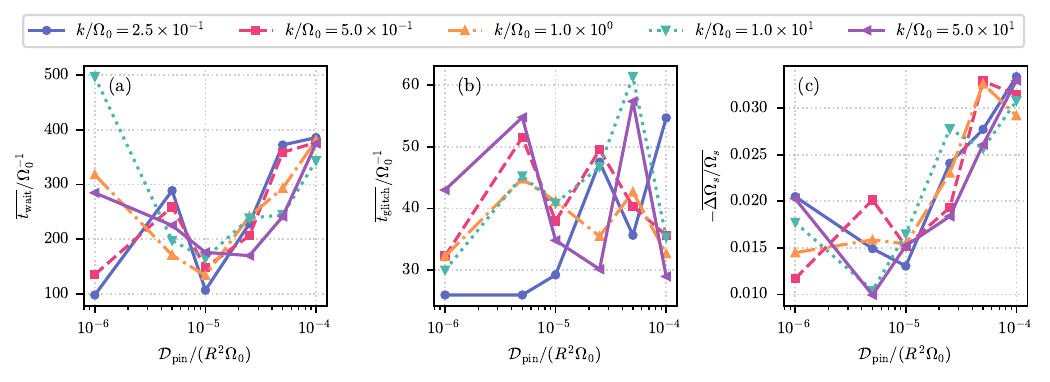}
    \caption{Average glitch measures across regimes I and II vs $\mathcal{D}_\text{pin}$ for different $k$.
    Left: waiting time $\overline{t_\text{wait}}$, middle: duration $\overline{t_\text{glitch}}$,
    right: size $-\overline{\Delta \Omega_\text{s}/\Omega_\text{s}}$).
    Each point averages over all glitches in a simulation, run for $t_\text{sim}=1500\,\Omega_0^{-1}$, usually containing $3\le N_\text{glitch}\le10$ glitches.}
    \label{fig:glitch-metrics-k-gamma}
\end{figure*}

Interestingly,
Figure~\ref{fig:glitch-progression} shows that the total vorticity begins to drop significantly before the glitch (i.e.~prior to $t_1$).
This can be explained by the fact that vortices near the boundary, which are the first to escape,
contribute the least to the overall angular momentum (see Appendix~\ref{app:angular-momentum}).
Therefore, it is the internal redistribution of vorticity,
rather than its flux through the boundary,
that produces the glitch,
and this occurs only once the initial instability is well developed.
Nonetheless, $\Omega_\text{s}$ and $\omega_\text{int}$ remain well correlated in time,
as we would expect provided that there are no strong inhomogeneities in the total vorticity.
Comparing the initial glitch shown in Figure~\ref{fig:initial-instability}
with the typical glitch shown in Figure~\ref{fig:glitch-progression},
we can now recognise the initial glitch as multiple events occurring simultaneously in different angular sectors of the domain.
This is a consequence of the near-axisymmetry of the initial conditions for the simulation, from which the initial glitch arises a dynamical instability with a discrete rotational symmetry.
We generally find in our simulations that the initial glitch has the longest waiting time and largest amplitude
(see Figure~\ref{fig:ang-mom-timeseries}),
making it atypical.
For this reason, 
we exclude initial glitches from the 
statistics 
that we present later in Section~\ref{sec:results-statistics}.

\subsection{Parameter dependence} \label{sec:results-parameter-dependence} 

Having demonstrated that our model can produce multiple glitches, we now investigate the
sensitivity of the results to the choice of model parameters.
Because the model equations are 
non-dimensionalised 
using the domain radius, $R$, and initial rotation rate, $\Omega_0$,
the results are 
controlled by five dimensionless parameters, which are the dimensionless versions of
$\dot{\Omega}$, $v_\text{crit}$, $\mathcal{D}_\text{free}$, $\mathcal{D}_\text{pin}$ and $k$.
Having chosen values for $\dot{\Omega}$ and $v_\text{crit}$ comparable to \citet{Liu2025ApJ}, we will focus on the 
remaining, model-dependent
parameters $\mathcal{D}_\text{free}$, $\mathcal{D}_\text{pin}$, and $k$. 
For the moment we will also fix the value of $\mathcal{D}_\text{free}=1\times10^{-4}\,R^2\Omega_0$, because this parameter directly controls the length scale of variations in $\omega_\text{free}$, and hence the degree of numerical resolution required in the simulations.
Later, in Section~\ref{sec:results-astro-scale}, we consider how the results scale to larger system sizes ($R$), which is equivalent to a rescaling of $\mathcal{D}_\text{free}$, $\mathcal{D}_\text{pin}$ and $v_\text{crit}$.

As shown in Figure~\ref{fig:parameter-space}(a), we have performed 70 simulations across a wide range of values for $\mathcal{D}_\text{pin}$ and $k$ .
Within this parameter space we have identified three regimes, numbered I, II and III, within which the simulations exhibit qualitatively different behaviour.
Below we describe the characteristic features of each regime, illustrated by three representative simulations that were performed up to a time $t=1500\,\Omega_0^{-1}$,
whose parameter values are given in Table~\ref{tab:baseline-parameters}.
In all cases, we find that there is an initial instability similar to that shown in Figure~\ref{fig:initial-instability},
although the number of filamentary structures depends on the choice of parameters, with smaller values of $\mathcal{D}_\text{pin}$ and larger values of $k$ favouring thinner, more numerous structures.

\subsubsection{Regime I}
For sufficiently large values of $\mathcal{D}_\text{pin}$ and $k$, we find that multiple glitches occur, and that the vorticity rapidly repins and becomes practically uniform between glitches.
In this regime, there is sufficient diffusion of pinned vorticity, $\mathcal{D}_\text{pin}$, that the vorticity voids are completely refilled in before the next glitch occurs, and hence there is little memory of previous glitches.
As a result, each glitch (apart from the first one) occurs in a similar fashion,
and the superfluid's effective rotation has quasi-periodic, step-like drops (see Figure~\ref{fig:parameter-space}(b)) similar 
to the default simulation shown in Figure~\ref{fig:glitch-progression}.

This ``memoryless'' behaviour is the characteristic feature of regime I.
Within this regime, as $k$ is increased, we find that the dynamics becomes more fine-scale, with each void breaking up into a chain of smaller voids as it drifts inwards.

\subsubsection{Regime II}
For smaller values of $\mathcal{D}_\text{pin}$,
each glitch leaves behind an under-density in the vorticity that persists for longer than the typical waiting time between glitches.
As a result, the pinned vorticity eventually comes to resemble a Swiss cheese,
as can be seen in Figure~\ref{fig:parameter-space}(c).
This leaves 
the system 
more prone to subsequent instabilities,
and hence glitches occur more frequently but in a less regular fashion.
This can be seen in the time series of the superfluid angular momentum in Figure~\ref{fig:parameter-space}(b).
As in regime I, for larger values of $k$ the dynamics becomes more fine-scale and intricate,
but the characteristic feature of regime II is that each glitch is shaped by the memory of previous ones.

Similar long-lived structures in the coarse-grained vorticity field
have previously been seen in both Gross--Pitaevskii models \citep[e.g.][]{Liu2025ApJ} and point-vortex models \citep[e.g.][]{Howitt2020,viswanathan2026pulsarglitchespresencevortex}.

\subsubsection{Regime III} \label{sec:results-regime-III}
For relatively small values of $k$ (compared to $\Omega_0$)
the initial instability occurs significantly later (see Figure~\ref{fig:parameter-space}(b)),
because vortices are slower to depin.
The time required for vortices to subsequently repin is also longer, and as a result the system never fully recovers following the initial glitch.
Instead, a large gyre of free vortices is formed (see Figure~\ref{fig:parameter-space}(c)), which leads to noticable oscillations in the superfluid vorticity (Figure~\ref{fig:parameter-space}(b)).
For small values of $\mathcal{D}_\text{pin}$ this gyre persists throughout the rest of the simulation,
whereas for larger $\mathcal{D}_\text{pin}$ it eventually exits 
the domain and leaves behind a region of depleted vorticity adjacent to the boundary (see Figure~\ref{fig:parameter-space}(c)).

In contrast to regimes I and II, in this regime the superfluid loses angular momentum faster than the crust spins down,
resulting in $\Omega_\text{s}$ becoming smaller than $\Omega_\text{c}$.
Once this situation occurs, the boundary condition, equation~\eqref{eqn:boundary-conditions},
does not permit the creation of vorticity, as would occur in a real superfluid.
In Section~\ref{sec:results-astro-scale},
we show that this unphysical situation can be avoided by modifying the boundary condition to allow vorticity to be generated at the boundary. 
However, for now we retain the simple boundary condition, equation~\eqref{eqn:boundary-conditions},
and only analyse results from regimes I and II.

\subsubsection{Glitch measures}

Simulations in each of regimes I and II exhibit multiple glitches,
and in Figure~\ref{fig:glitch-metrics-k-gamma} we present
the 
dependence of the average glitch measures ($\overline{t_\text{wait}},\,\overline{t_\text{glitch}},\,\overline{-\Delta\Omega_\text{s}/\Omega_\text{s}}$) on the model parameters $\mathcal{D}_\text{pin}$ and $k$ for
those simulations. 

Figures~\ref{fig:glitch-metrics-k-gamma}(a) and 
(c) show that the average waiting time and glitch size are positively correlated with $\mathcal{D}_\text{pin}$ for $\mathcal{D}_\text{pin}\ge 1\times10^{-5}$ (roughly corresponding to regime I), but have no clear dependence on $k$.
This is consistent with our earlier observation that smaller values of $\mathcal{D}_\text{pin}$ allow fine-scale vorticity structures to form and persist,
which are more easily destabilised as Magnus forces accumulate,
leading to smaller, more frequent glitches.
Additionally, Figure~\ref{fig:glitch-metrics-k-gamma}(b) shows that there is no systematic dependence of the average glitch duration on
either $\mathcal{D}_\text{pin}$ or $k$. 

\subsection{Chaotic nature of glitches} \label{sec:results-sensitivity-initial-conditionss}

\begin{figure}
    \centering
    \includegraphics[width=1\linewidth]{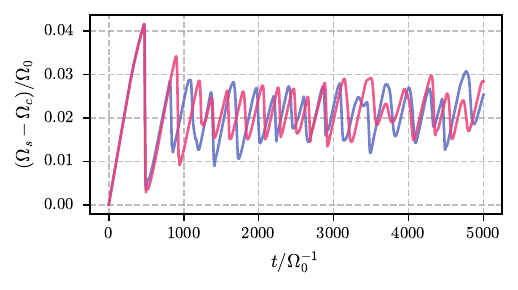}
    \caption{Time series of the rotational lag, $\Omega_\text{s}-\Omega_\text{c}$, for two simulations with the default 
    parameters (see Table~\ref{tab:baseline-parameters}) but different random initial noise in the pinned vorticity, $\omega_\text{pin}$.
    The trajectories initially diverge exponentially,
    but remain statistically similar throughout the subsequent evolution.
    }
    \label{fig:stochasticity}
\end{figure}

A possible limitation of a hydrodynamic model,
such as that presented here,
is that it can only describe smooth fields, such as the macroscopic vorticity, that must be interpreted as averages over many discrete vortices.
We might therefore expect the output from a hydrodynamic model to be smoother, and less stochastic, than the output from a model featuring many discrete degrees of freedom \citep[such as a point-vortex model or cellular automaton, e.g.][]{WarszawskiMelatos2008MNRAS}.
Indeed, the vortex avalanche picture of glitches is predicated on a system of vortices that interact locally, rather than through mean fields.
However, it is well known that (non-linear) hydrodynamic models are able to produce chaotic behaviour, with statistically self-similar structure across a range of scales, which are the essential features of avalanche dynamics.
Before examining the statistics of the glitches produced by our model,
we first demonstrate its chaotic nature,
i.e.~its sensitive dependence on initial conditions.

We have performed 
two simulations using the same default parameters listed in Table~\ref{tab:baseline-parameters}, but with different realisation of the initial noise in the pinned vorticity. Figure~\ref{fig:stochasticity} shows time series of the rotational lag for these two simulations, i.e.~$\Omega_\text{s}-\Omega_\text{c}$.
Initially, the two 
simulations are indistinguishable, 
with their initial glitches occurring simultaneously.
However, after this point the simulations diverge exponentially, and all subsequent 
glitches occur at different times and with different sizes.
Despite this, the two simulations remain statistically similar, with comparable values for glitch sizes, durations and waiting times.

\begin{figure*}
    \centering
    \includegraphics[width=1\linewidth]{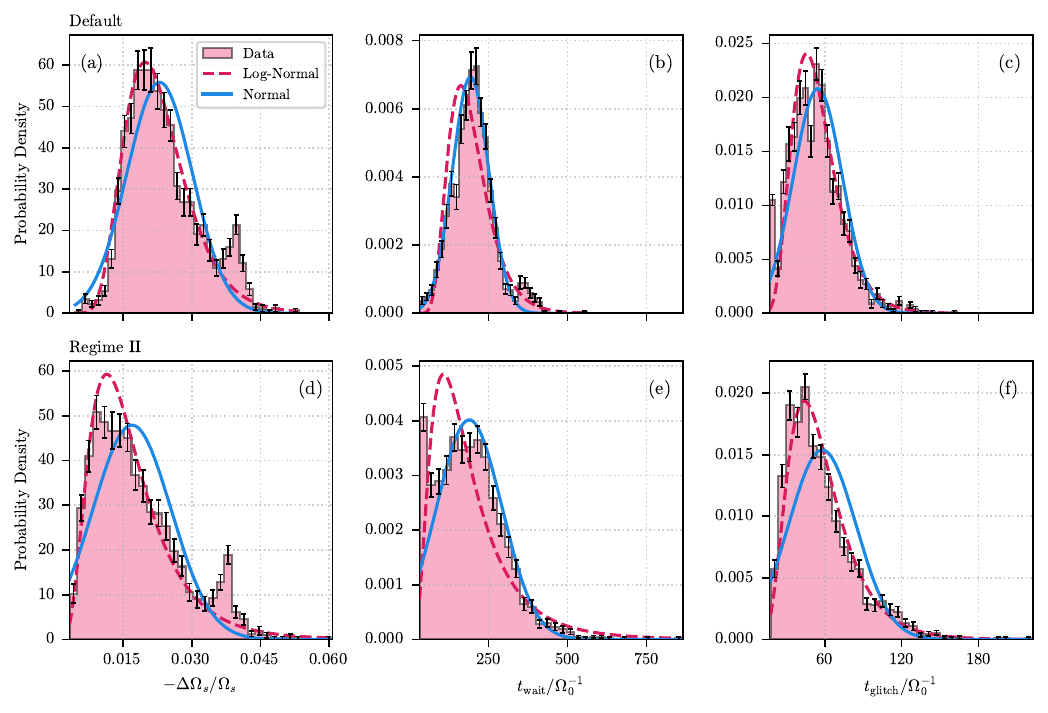}
    \caption{Probability density distributions for glitch measures.
    Columns separate glitch size ($-\Delta\Omega_\text{s}/\Omega_\text{s}$),
    wait time ($t_\text{wait}$), and duration ($t_\text{glitch}$) from left to right.
    \emph{Top row}: Default parameters; \emph{bottom row}: Regime II parameters (Table~\ref{tab:baseline-parameters}).
    Raw data is in pink.
    Uncertainties are shown with solid black bars/caps, and are evaluated using bootstrapping with 10,000 samples.
    Log-normal (dashed red) and truncated normal (solid blue) distributions are fitted to data excluding the initial glitches.
    The quality of the fits is determined by Akaike information criterion and given in Table~\ref{tab:fit-values} in Appendix~\ref{app:glitch-statistics-contd}.}
    \label{fig:glitch-statistics}
\end{figure*}

\subsection{Glitch Statistics} \label{sec:results-statistics}

We have performed $100$ simulations for both the default and the regime II parameters (see Table~\ref{tab:baseline-parameters}), using different random seeds for the initial noise in each simulation.
The simulation time in each case is $t=5000\,\Omega_0^{-1}$, corresponding to a $50\%$ spin down.
Figure~\ref{fig:glitch-statistics} shows histograms of probability density for glitch size, wait time, and duration, including the initial glitches, with $N=1793$ and $N=1853$ total glitches for the default and regime II parameters, respectively. Uncertainties are evaluated using statistical bootstrapping over $10,000$ iterations, sampling entire simulations to preserve intra-simulation correlations.

The distribution of glitch sizes in both cases (Figures~\ref{fig:glitch-statistics}(a) and (d)) is bimodal,
with a small peak of large glitches that is entirely due to the initial glitches in each simulation.
Even if we discard these initial glitches,
the remaining distributions do not show a clear power-law behaviour,
as would be expected for an avalanching process governed by self-organised criticality.
However, the range of glitch sizes in the data covers less than a factor of 10 (relative to the peak of the distribution),
which is too small a range for a power law to be detected unambiguously.
Multiple simulations in larger domains (with greater numerical resolution)
would be required in order to meaningfully test for scale-invariance in the glitch dynamics.
Nonetheless, it is interesting to compare the distributions produced by the two sets of model parameters.
For the regime~II simulations, the distribution of glitch sizes skews towards smaller values, and that of wait times broadens,
with an additional peak at very short wait times.
This is consistent with our earlier description of regime~II,
which has more frequent, less regular glitches than regime~I.

Log-normal and truncated normal distributions are fitted to the data excluding the initial glitches, using maximum likelihood estimators (the exact data excluding initial glitches are shown in Figure~\ref{fig:glitch-stats-continued}). Goodness of fit is determined by Akaike information criterion (see Table~\ref{tab:fit-values} and Appendix~\ref{app:glitch-statistics-contd}). Log-normal is the best-fitting distribution for glitch size and duration, and the truncated normal distribution is the best-fitting distribution for wait times. The log-normal distributions implicitly suggest that there are competing random processes that contribute to glitch size and duration. We choose not to fit power-law and exponential distributions here because the data are modal. However, in Figure~\ref{fig:glitch-stats-continued} (Appendix~\ref{app:glitch-statistics-contd}), we fit power-law and exponential distributions to the the right hand, decreasing part of the data. We find that in this region, the exponential distribution is a better fit for the regime II wait time distribution, otherwise the best fitting distributions are the same.

Finally, we consider the distribution of the lag, $\Omega_\text{s}-\Omega_\text{c}$, at the start and end of each glitch
(i.e.~the peaks and troughs in the times series of the lag).
Following ideas from earthquake mechanics \citep{Shimazaki_Nakata_GRL_1980}, glitches can be categorised as time predictable if they occur when a critical stress is reached (producing a $\delta$-function in the distribution of the peaks of the lag) or slip predictable if they relax to a fixed minimum stress post-glitch/quake (producing a $\delta$-function in the distribution of the troughs of the lag) \citep[see][]{antonelli_insights_2022}. Using the default and regime II ensembles of simulations, we compute the distributions of the peaks and troughs of $\Omega_\text{s}-\Omega_\text{c}$ (using our glitch detection to determine the peaks and troughs) and find that they are spread and have similar widths within each parameter set, (see Appendix~\ref{app:glitch-statistics-contd}), suggesting our model is neither purely time nor slip predictable.

\begin{figure*}
    \centering
    \includegraphics[width=1\linewidth]{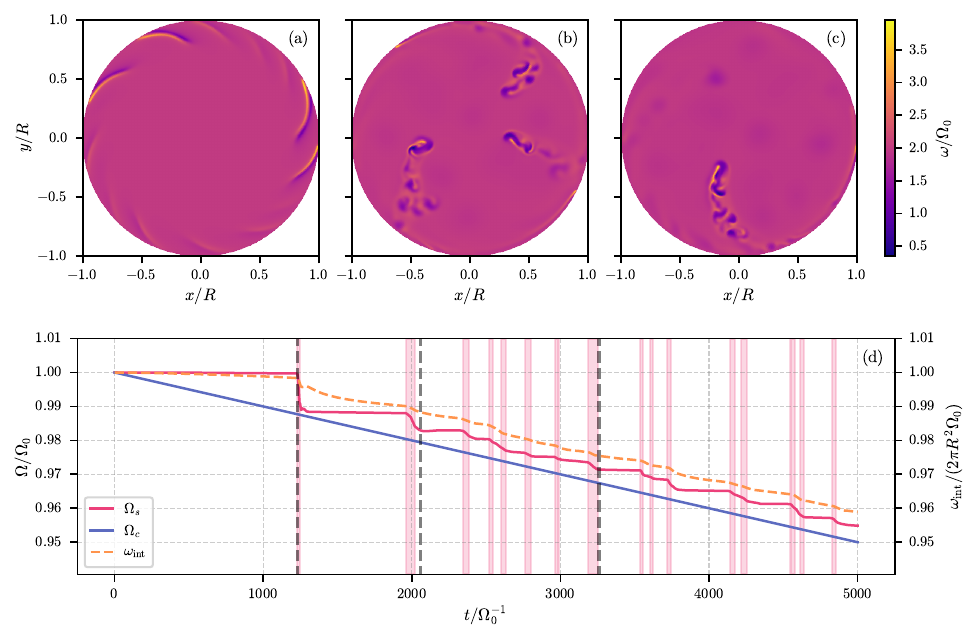}
    \caption{Results from Large Domain simulation (parameters in Table~\ref{tab:baseline-parameters}).
    Panels~(a)--(c) show snapshots of the total superfluid vorticity at $t = 1230\,\Omega_0^{-1}$, $2060\,\Omega_0^{-1}$, and $3260\,\Omega_0^{-1}$.
    Panel~(d) shows time series of superfluid effective rotation, $\Omega_\text{s}$ (solid pink), crustal angular velocity, $\Omega_\text{c}$ (solid blue), and integrated vorticity, $\omega_\text{int}$ (dashed orange).
    Glitches (detected via the algorithm described in Section~\ref{sec:glitch-detection})
    are highlighted in pink, and the dashed vertical lines indicate the times plotted in panels~(a)--(c).
    A movie of this simulation is available in the \href{https://doi.org/10.5281/zenodo.23122108}{Zenodo repository} \citep{perkins_2026_zenodo} and in the online supplementary material.}
    \label{fig:astro}
\end{figure*}

\subsection{Larger domain and smaller spin-down}\label{sec:results-astro-scale}
The main motivation for developing a hydrodynamic model
is that it can be applied to dynamics on larger scales than is achievable in any microscale or mesoscale model.
Having initially chosen parameter values in order to reproduce similar results to those previously obtained in Gross--Pitaevskii and point-vortex simulations,
we now take a step towards the real neutron star regime by increasing the effective domain radius ($R$) and decreasing the spin-down rate ($\dot \Omega$).
Specifically, we take our default parameters (see Table~\ref{tab:baseline-parameters})
and increase the effective domain radius by a factor of $3$,
which corresponds to scaling the dimensionless $\mathcal{D}_\text{pin}$ and $\mathcal{D}_\text{free}$ by a factor $1/3^2$ and $v_\text{crit}$ by a factor $1/3$.
We also reduce $\dot \Omega$ by a factor of $10$, in order to permit a broader range of waiting times.
(See the ``Large Domain'' parameters listed in Table~\ref{tab:baseline-parameters}).
In order to resolve the finer-scale features that arise when using these smaller diffusion coefficients, the numbers of azimuthal and radial polynomials in the simulation are increased to $N_\varphi=N_r=512$.

Unfortunately, with these new parameter values we find that the superfluid loses angular momentum faster than the crust spins down, and hence $\Omega_\text{s}<\Omega_\text{c}$.
In Appendix~\ref{app:energy}, we show how this leads to unphysical behaviour.
Similar behaviour occurred in regime III (Section~\ref{sec:results-regime-III}) when the parameter $k$ was made smaller.
Here, the value of $k$ has not changed, but having reduced $\dot\Omega$, the spin-down time-scale is now longer than the time-scale for diffusion of (free) vorticity across the domain, which results in a similar outcome.

This unphysical behaviour can be remedied in one of two ways.
One is to increase $\dot\Omega$ (or further decrease $\mathcal{D}_\text{free}$) to maintain the previous ordering of time-scales.
The other is to change the boundary condition for $\omega_\text{free}$ such that vorticity is created at the boundary if the superfluid rotates slower than the crust.
In particular, we have tested a new boundary condition for the free vorticity:
\begin{equation}\label{eq:energy-preserving-boundary-condition}
    \omega_\text{free} = 2\Omega_\text{c}-\omega_\text{pin} \qquad \mbox{at $r=R$.}
\end{equation}
Physically, this corresponds to matching the vorticity of the superfluid to that of the crust at the outer boundary.
We have found that using the boundary condition given by equation~\eqref{eq:energy-preserving-boundary-condition} rectifies the unphysical behaviour found here and in Section~\ref{sec:results-regime-III}.

With this boundary condition and the Large Domain parameters,
the simulation behaves qualitatively like the default case presented earlier (Section~\ref{sec:results-repeated-instabilities})
except that the vorticity structures have a smaller scale (relative to the domain size) and glitches occur less frequently (as expected for a smaller spin-down rate).
Figure~\ref{fig:astro}(a)--(c) shows snapshots of the total superfluid vorticity at three separate times, which correspond to the initial instability and the end of two subsequent glitches.
We note that, as shown in panel~(b),
a single glitch often involves instabilities being triggered at multiple sites almost simultaneously.
This can lead to ambiguity as to the number of glitches,
and their precise start and end times.

The time series of $\Omega_\text{s}$ and $\omega_\text{int}$, shown in Figure~\ref{fig:astro}(d),
differ from those of the default simulation, shown in Figure~\ref{fig:ang-mom-timeseries},
in two important respects.
First, $\Omega_\text{s}$ is less regular, with a wider variety of glitch sizes and waiting times.
Scaling up the effective size of the system, $R$,
and increasing the spin-down time-scale,
has broadened the distribution of these glitch statistics, as expected.
Second, $\omega_\text{int}$ is even smoother, in comparison with $\Omega_\text{s}$, than in Figure~\ref{fig:ang-mom-timeseries},
though the two time series remain fairly well correlated.
This strengthens the conclusion already drawn in Section~\ref{sec:results-repeated-instabilities},
that glitches are produced by internal redistribution of vorticity,
rather than by changes in the total vorticity of the superfluid.

\section{Discussion} \label{sec:discussion}

\subsection{Avalanches or hydrodynamic instability?}

In the introduction, we already summarised the main paradigms suggested to explain how glitches are triggered in neutron stars.
Because our model is hydrodynamical, the trigger in our simulations is necessarily a hydrodynamic instability.
Nevertheless, many of the results of our model are consistent with the predictions of the avalanche model,
which is usually described in terms of self-organised criticality (SOC), rather than hydrodynamics.
In the SOC paradigm, we regard the system as being composed of many discrete elements
\citep[which could be individual vortices or collections of vortices, e.g.][]{WarszawskiMelatos2008MNRAS}
that are governed by local, non-linear interactions featuring a threshold activation.
If such a system is slowly driven towards instability
(i.e.~by the gradual spin down of the crust)
a globally critical state may be achieved, typically featuring power-law spatial correlation \citep[e.g.][]{jensen1998book,Melatos2008ApJ}.
In a hydrodynamic system, by contrast, interactions are nonlocal, and power-law correlation may instead arise through non-linear energy transfers.
Despite this apparent dichotomy between hydrodynamic models and SOC models,
we note that one of most studied exemplars of SOC and avalanches is magnetic reconnection in the Earth's magnetosphere \citep{ChapmanWatkins01},
for which avalanches are triggered by hydrodynamic instabilities.
Moreover, our hydrodynamic results exhibit qualitatively similar results to those from previous Gross--Pitaevskii and point-vortex models
that were interpreted in terms of avalanches and SOC \citep[e.g.][]{WarszawskiMelatos2011MNRAS,Howitt2020,Liu2025ApJ,viswanathan2026pulsarglitchespresencevortex}.

One of the main predictions of SOC theory is a power law distribution of avalanche sizes.
Unfortunately, in order to demonstrate such a distribution requires a data set featuring a wide range of sizes,
and hence simulations of very high resolution
(or, equivalently, very many degrees of freedom).
The preliminary simulations presented here have only a narrow range of glitch sizes, $\Delta\Omega_\text{s}/\Omega_\text{s}$, which is better described by a log-normal distribution.

The hydrodynamic instability that triggers glitches in our system appears to be a (barotropic) shear instability within the superfluid (see Appendix~\ref{app:shear-instability}),
as opposed to the two-fluid or interfacial instabilities previously considered (see references in Section~\ref{sec:intro}).

\subsection{From meso- to macro-scale}

The vorticity voids that form in our simulations are at least qualitatively similar to those seen in the GP simulations of \citet{Liu2025ApJ}
and the point-vortex simulations of \citet{Howitt2020,viswanathan2026pulsarglitchespresencevortex}.
However, the size of the voids they observed was typically comparable to the average distance between vortices,
which is a scale too small to ever be resolved in a hydrodynamic model.
In our model, the size of the voids, and their longevity, is determined by the parameters $\mathcal D_\text{free}$ and $\mathcal D_\text{pin}$.
Reducing the magnitude of these parameters is therefore desirable not only to achieve a wider distribution of glitch sizes,
but also to better represent the small-scale dynamics,
and to extrapolate our results towards the parameter regime of real neutron stars.

How, then, should the values of $\mathcal{D}_\text{pin}$ and $\mathcal{D}_\text{free}$
be chosen in order to best model a neutron star?
Since these parameters are only a crude macroscopic representation of the complex (and temperature dependent) creep and scattering of microscopic vortices in the crust,
we can only try to infer reasonable values based on our model's behaviour.
In all of the results we have presented,
we took the (dimensional) value of $\mathcal{D}_\text{free}$ to be approximately equal to $\dot{\Omega}R^2/\Omega_0$,
because larger values generally did not lead to glitches.
Assuming that this result also applies to real neutron stars,
we can obtain constraints on their values of $\mathcal{D}_\text{free}$.
In particular, glitches are often observed in relatively young neutron stars known as isolated radio pulsars and rarely observed in millisecond radio pulsars. Thus, a value of $\mathcal{D}_\text{free}$ in NS crust should be comparable to $\dot{\Omega}R^2/\Omega_0$ of young pulsars, but much bigger than the same quantity derived for millisecond pulsars. Young pulsars have spin period $P\sim 0.5$~s and spin period derivative $\dot P \sim 10^{-15}$~s~s$^{-1}$ \citep{Lorimer2012book}, which translates into $\Omega_0 =2\pi/P \approx 12.6$\,s$^{-1}$ and $\dot{\Omega} = -2\pi \dot P / P^2\approx -2.5\times 10^{-14}$\,s$^{-2}$. Millisecond pulsars have $P\sim 0.003$~s and $\dot P\sim 10^{-20}$~s~s$^{-1}$ which translates into  $\Omega_0 \approx 2.1\times 10^3$\,s$^{-1}$ and $\dot \Omega \approx 7\times 10^{-15}$\,s$^{-2}$.
Taking $R = 10$\,km, these observations imply that 
$3\times 10^{-6} \ll \mathcal{D}_\text{free} \leq 2\times 10^{-3}$ cm$^2$/s.

In our model, the glitching behaviour depends significantly on the ratio $\mathcal{D}_\text{pin} / \mathcal{D}_\text{free}$, as described in Section~\ref{sec:results-parameter-dependence}.
Our regimes~I and II mirror the
well-known dichotomy between the large, quasi-periodic glitches of Vela-like pulsars
and the more stochastic glitches of Crab-like pulsars
\citep[e.g.][]{Antonopoulou2022RPPh}.
We therefore speculate that Vela-type pulsars have relatively large values of $\mathcal{D}_\text{pin}$ (comparable to $\mathcal{D}_\text{free}$), whereas Crab-type pulsars have smaller $\mathcal{D}_\text{pin}$.
Of course, both of these quantities could vary significantly between pulsars, due to variations in temperature, composition, compactness, and number of impurities within the inner crust.

The remaining dynamical parameter in the model is the pinning/depinning rate, $k$. 
In our results, we found that glitches occurred only if $k \gtrsim \Omega_0$, which is a condition that we would expect to be satisfied in all neutron stars. 
In principle, both $k$ and $\mathcal D_\text{free}$ could be determined from point-vortex calculations by measuring the correlation functions for vortices. However, the results would depend sensitively on the assumed pinning landscape in the crust \citep[e.g][]{Antonelli2020MNRAS}, which is not well known.

Although, in principle, a hydrodynamic model such as ours is not restricted computationally by the number of vortices, questions remain as to how the model will respond to parameters at astrophysical or near astrophysical scales. The ratio of waiting time to rise time, $t_\text{wait}/t_\text{glitch}$, in the Vela pulsar is on the order of $10^6$ \citep{Antonopoulou2022RPPh}, whereas in our simulations this ratio is only $\sim5$ (see Figure~\ref{fig:glitch-metrics-k-gamma}).
We do not foresee that accurately simulating pulsar glitches, with the aim of recovering the correct ratio of time-scales, will be computationally accessible.  However, efforts to do so would require paying careful attention to the time stepping during and between glitches, as high temporal resolution is required during a glitch, and much larger steps can be taken during the steady evolution between.

\subsection{Future work}
An obvious limitation of our results is that they model the superfluid in the crust in two dimensions only.
In the future we plan to extended our model to three dimensions,
beginning with equations~\eqref{eq:pinned_vorticity} and \eqref{eq:free_vorticity}.
However, these equations do not currently include the vortex tension force
associated with the vorticity distribution within each fluid element \citep[see e.g.][]{NemirovskiiJLTP2020},
which could potentially be significant for the dynamics.
Moreover, mutual friction plays a more subtle role in a three-dimensional fluid than in the two-dimensional fluid considered here, owing to the anisotropy in the direction of the local vorticity.
These additional complexities
(as well as uncertainty about the most representative boundary conditions for
the crust-core boundary and indeed for macroscopic superfluid models more generally)
put solving the three-dimensional problem beyond the scope of the present work.

\section*{Acknowledgements}

A.I. and C.P. research is supported by the Royal Society University Research Fellowship URF\textbackslash R1\textbackslash 241531. T.W. acknowledges support from Science and Technology Facilities
Council grant ST/W001020/1.
The authors thank M. Antonelli, V. Graber and R. McShane for many fruitful discussions and feedback.
The authors are grateful for discussions prompted by COST Action
SCALES, CA24139, which is supported by COST (European Cooperation
in Science and Technology). 
The authors acknowledge the Comet HPC facility at Newcastle University for providing computational resources that have contributed to the research results reported within this paper 
\url{https://hpc.researchcomputing.ncl.ac.uk/}.
The authors acknowledge the use of Gemini (Google DeepMind, \url{https://deepmind.google/gemini}) for checking derivations, producing plotting scripts, and language editing during manuscript preparation.

\section*{Data Availability}

Results of the key numerical simulations are available in the \href{https://doi.org/10.5281/zenodo.23122108}{Zenodo repository, https://doi.org/10.5281/zenodo.23122108} \citep{perkins_2026_zenodo}. This includes a Jupyter notebook, which allows reading of the data and reproduction of all the figures we present including the movies.



\bibliographystyle{mnras}
\bibliography{papers} 




\appendix

\section{Angular Momentum and Effective Angular Velocity} \label{app:angular-momentum}

For computational (and conceptual) reasons,
it is convenient to express the angular momentum of the superfluid
(and hence its effective rotation rate)
in terms of either the stream function or the vorticity.

\subsection{In terms of the stream function}
The velocity of a two-dimensional, incompressible fluid
in the $xy$-plane can always be expressed in terms of a stream function, $\psi$, as $\mathbfit{u} = \nabla\times(\psi\mathbfit{e}_z)$,
where $\psi$ is defined up to an arbitrary constant.
The total angular momentum of the fluid within the domain $D$ is then given by
\begin{equation} \label{eqn:fluid-angular-momentum-defintion}
    \mathbfit{L}
    =
    \rho\int_D\mathrm{d}^2\mathbfit r
    \,
    (\mathbfit r \times \mathbfit{u})\,,
\end{equation}
where $\rho$ is the (constant) mass density of the fluid
and $\mathbfit{r} = (x,y,0)$ is the two-dimensional position vector.
In terms of the stream function, the integrand here can be expressed in the equivalent form
\[
  \mathbfit r \times \mathbfit{u} = 2\psi\mathbfit{e}_z - \nabla\cdot(\psi \mathbfit r)\mathbfit{e}_z.
\]
If the two-dimensional domain $D$ is bounded by a single, impenetrable curve,
then we can choose the arbitrary constant in $\psi$ such that $\psi=0$ on the boundary.
In that case, the second term makes zero contribution to the domain integral, and we have simply
\begin{align} \label{eqn:L-psi-2}
    \mathbfit{L} = 2\rho\mathbfit{e}_z\int_D\mathrm{d}^2\mathbfit{r}\,\psi.
\end{align}
To calculate the effective angular velocity of the fluid,
we divide $\mathbfit{L}$ by the fluid's moment of inertia,
i.e.~$\boldsymbol{\Omega} = \mathbfit{L}/I$. 
In the case of a circle of radius $R$,
the moment of inertia is given by
$I = \pi\rho R^{4}/2$, and so the effective rotation is 
\begin{equation} \label{eq:Omega_s-psi}
    \boldsymbol{\Omega} = \frac{4\mathbfit{e}_z}{\pi R^4}\int_{r<R}\mathrm{d}^2\mathbfit{r}\,\psi,
\end{equation}
where $r = \|\mathbfit{r}\|$.

\subsection{In terms of the vorticity}
For a circular domain, these results can also be written in terms of the vorticity, $\boldsymbol{\omega} = \nabla\times\mathbfit{u}$.
To do so, we first note that
\[
  \mathbfit{r}\times\mathbfit{u} = \frac{1}{2}(R^2-r^2)\boldsymbol{\omega} - \nabla\times\left[\frac{1}{2}(R^2-r^2)\mathbfit{u}\right]\,.
\]
Integrating this over the domain, the second term vanishes upon using Stokes' theorem, and we are left with
\begin{equation} \label{eqn:angular-momentum-sf-omega}
    \mathbfit{L} = \frac{\rho}{2}\int_{r<R} \mathrm{d}^2\mathbfit{r}\, (R^2-r^2)\boldsymbol{\omega}.
\end{equation}
The effective angular velocity then becomes
\begin{equation} \label{eqn:effective-rotation-sf-omega}
    \boldsymbol{\Omega} = \frac{1}{\pi R^4}\int_{r<R}\mathrm{d}^2\mathbfit{r}\,(R^2-r^2)\boldsymbol{\omega},
\end{equation}
after dividing by $I$ as before.
This result shows that the effective angular velocity is a weighted average of $\boldsymbol{\omega}/2$, with a weight function that vanishes at the boundary $r=R$.

\section{Linear Instability}\label{app:shear-instability}
\begin{figure}
    \centering
    \includegraphics[width=\linewidth]{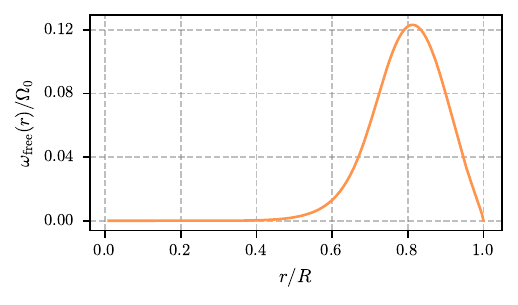}
    \caption{Axisymmetric part of the free vorticity, 
    $\omega_\text{free}(r)=(2\pi)^{-1}\int_0^{2\pi} \mathrm{d}\varphi\, \omega_\text{free}$, at $t=467\,\Omega_0^{-1}$
    from the same simulation presented in Figure~\ref{fig:initial-instability}, shortly before the initial glitch.}
    \label{fig:initial-instability-peak}
\end{figure}

To show that the vorticity features appearing in Figure~\ref{fig:initial-instability}
arise from a shear instability,
we will consider the growth of linear perturbations in equations~\eqref{eqn:pinned-continuity}--\eqref{eqn:vorticity}.
Because these equations contain two different diffusivities,
$\mathcal{D}_\text{pin}$ and $\mathcal{D}_\text{free}$,
they could potentially produce a Turing-type instability or a double-diffusive instability, such as Goldreich--Schubert--Fricke (GSF) instability.
However, we have verified that glitches can still occur in our simulations even if $\mathcal{D}_\text{pin} = \mathcal{D}_\text{free}$,
which rules out such instabilities.

Since the instability
arises as a perturbation to a roughly axisymmetric state,
we will linearise equations~\eqref{eqn:pinned-continuity}--\eqref{eqn:vorticity}
about a state in which $\omega_\text{pin}$ and $\omega_\text{free}$ are given functions of $r$.
To simplify the calculation, we will assume
$\mathcal{D}_\text{pin}=0$, i.e.~perfect pinning,
and we will take the limit of large depinning rate, $k\to\infty$;
the latter is valid provided that the growth rate of the instability is much smaller than $k$.
In that case, we can replace equations~\eqref{eqn:pinned-continuity} and \eqref{eqn:free-continuity}
with a single equation for the total vorticity:
\begin{equation} \label{app-eqn:single-fluid}
    \frac{\partial \omega}{\partial t}-\mathcal{D}_\text{free}\nabla^2(f\omega)=-\mathbfit{v}\cdot\nabla(f\omega).
\end{equation}
We now introduce small perturbations to a state in which $\omega$ and $f$ are given functions of $r$, and in which $\mathbfit{v}$ has only a $\varphi$-component.
The perturbations are then governed by the linearised equation
\begin{equation}
    \frac{\partial \omega'}{\partial t} + \frac{\mathrm{d}(f\omega)}{\mathrm{d}r}v_r' = \left(\mathcal{D}_\text{free}\nabla^2 - \frac{v_\varphi}{r}\frac{\partial}{\partial\varphi}\right)(f\omega' + f'\omega),
\end{equation}
where primes indicate linear perturbations.
Because $f$ is a function of $\|\mathbfit{v}\|$, where $\mathbfit{v}$ has only a $\varphi$-component in the unperturbed state,
the perturbations to $f$ are proportional to $v_\varphi'$,
and can be expressed in the form
\begin{equation}
  f' = \frac{\mathrm{d}f/\mathrm{d}r}{\mathrm{d}v_\varphi/\mathrm{d}r}v_\varphi'.
\end{equation}
The entire linearised equation can then be expressed solely in terms of perturbations to the stream function, $\psi'$, with
\begin{equation}
\begin{split}
    \left(\frac{\partial}{\partial t}\nabla^2 - \frac{\mathrm{d}(f\omega)}{\mathrm{d}r}\frac{1}{r}\frac{\partial}{\partial\varphi}\right)\psi' = &\left(\mathcal{D}_\text{free}\nabla^2 - \frac{v_\varphi}{r}\frac{\partial}{\partial\varphi}\right)\\&\times\left(f\nabla^2 + \omega\frac{\mathrm{d}f/\mathrm{d}r}{\mathrm{d}v_\varphi/\mathrm{d}r}\frac{\partial}{\partial r}\right)\psi',
    \label{eq:instability}
\end{split}
\end{equation}

If the fraction of unpinned vorticity, $f$, is a constant, then this reduces to the classical Orr--Sommerfeld equation for perturbations to a shear flow,
except that the instability growth rate is reduced by a factor of $f$.
In that case, it is well known that instability is driven by the second term on the left-hand side of equation~\eqref{eq:instability},
and that instability requires there to be a local maximum in the vorticity $\omega$ within the domain
\citep[this is Fj{\o}rtoft's theorem,][]{fjortoft_application_1950}.
In our case, with $f$ a function of $r$, the result is more complicated.
However, the additional terms on the right-hand side of equation~\eqref{eq:instability} do not change the mathematical form of the equation,
so it seems likely that a similar instability can arise,
except that now it is the \emph{free} vorticity, $\omega_\text{free}=f\omega$, that appears on the left-hand side.
Figure~\ref{fig:initial-instability-peak} shows that a maximum in $\omega_\text{free}(r)$ does indeed develop in the simulation presented in Section~\ref{sec:results-repeated-instabilities} shortly before it first glitches.

\section{Glitch Statistics Continued}\label{app:glitch-statistics-contd}
\begin{figure*}
    \centering
    \includegraphics[width=\linewidth]{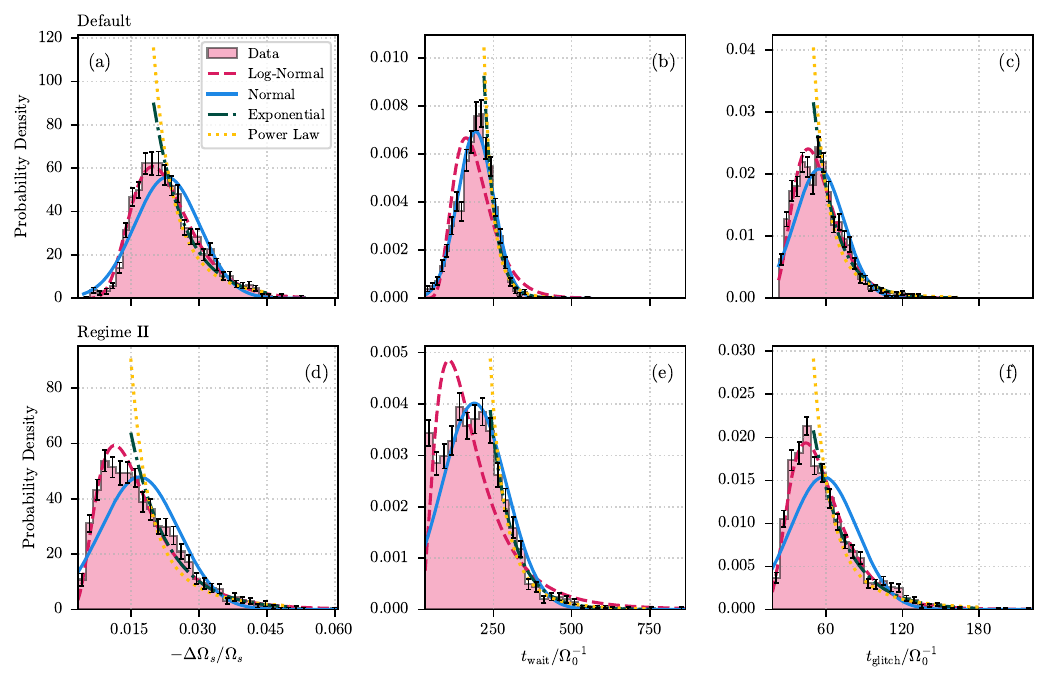}
    \caption{Probability density distributions for glitch measures excluding initial glitches. Columns separate glitch size($-\Delta\Omega_\text{s}/\Omega_\text{s}$),
    wait time ($t_\text{wait}$), and duration ($t_\text{glitch}$) from left to right. \emph{Top row}: Default parameters; \emph{bottom row}: Regime II parameters (Table~\ref{tab:baseline-parameters}).  Raw data is in pink. Uncertainties are shown with solid black bars/caps, and are evaluated using bootstrapping with 10,000 samples. Log-normal (dashed red), truncated normal (solid blue), power-law (dotted yellow), and exponential (dash dot green) distributions are fitted to data. Power-law and exponential distributions are only fitted to the decreasing `tails' of each distribution.}
    \label{fig:glitch-stats-continued}
\end{figure*}

\begin{table*}
\centering
\caption{Summary of fitted distribution parameters and goodness-of-fit statistics.}
\label{tab:fit-values}
\small
\begin{tabular}{lllccccc}
\toprule
\textbf{Measure} & \textbf{Distribution} & \textbf{Fit Domain} & \textbf{Fit Parameters} & $\mathbf{\Delta\text{AIC}_{\text{full}}}$ & $\mathbf{\Delta\text{AIC}_{\text{cond}}}$ & $\mathbf{\text{KS}_{\text{cond}}}$ ($D$) & $\mathbf{p_{\text{cond}}}$ \\
\midrule
\multicolumn{8}{l}{\textbf{Regime I (Default Parameters)}} \\
\addlinespace[0.5ex]
$-\Delta\Omega_\text{s}/\Omega_\text{s}$
  & Log-Normal        & $(0, \infty)$ & $\mu_{\ln} = -3.822,\quad \sigma_{\ln} = 0.3155$ & 0.00 & 0.00 & 0.022 & $6.75 \times 10^{-1}$ \\
  & Exponential       & $[2.00 \times 10^{-2}, 4.50 \times 10^{-2}]$ & $\tau = 6.952 \times 10^{-3}$ & N/A & 24.79 & 0.075 & $1.66 \times 10^{-5}$ \\
  & Truncated Normal  & $[0, \infty)$ & $\mu = 0.02298,\quad \sigma = 0.007150$ & 114.24 & 53.13 & 0.057 & $2.09 \times 10^{-3}$ \\
  & Power Law         & $[2.00 \times 10^{-2}, 4.50 \times 10^{-2}]$ & $\alpha = 4.585$ & N/A & 87.84 & 0.132 & $4.04 \times 10^{-16}$ \\
\addlinespace
$t_{\text{wait}}/\Omega_0^{-1}$
  & Truncated Normal  & $[0, \infty)$ & $\mu = 193.1,\quad \sigma = 57.53$ & 0.00 & 0.00 & 0.073 & $8.74 \times 10^{-3}$ \\
  & Exponential       & $[2.20 \times 10^{2}, 4.50 \times 10^{2}]$ & $\tau = 34.18$ & N/A & 1.41 & 0.080 & $2.89 \times 10^{-3}$ \\
  & Power Law         & $[2.20 \times 10^{2}, 4.50 \times 10^{2}]$ & $\alpha = 8.227$ & N/A & 19.93 & 0.105 & $2.48 \times 10^{-5}$ \\
  & Log-Normal        & $(0, \infty)$ & $\mu_{\ln} = 5.211,\quad \sigma_{\ln} = 0.3461$ & 315.82 & 119.51 & 0.218 & $1.02 \times 10^{-21}$ \\
\addlinespace
$t_{\text{glitch}}/\Omega_0^{-1}$
  & Log-Normal        & $(0, \infty)$ & $\mu_{\ln} = 3.941,\quad \sigma_{\ln} = 0.3416$ & 0.00 & 0.00 & 0.026 & $5.49 \times 10^{-1}$ \\
  & Exponential       & $[5.00 \times 10^{1}, 1.63 \times 10^{2}]$ & $\tau = 17.57$ & N/A & 14.51 & 0.052 & $1.21 \times 10^{-2}$ \\
  & Power Law         & $[5.00 \times 10^{1}, 1.63 \times 10^{2}]$ & $\alpha = 4.595$ & N/A & 73.37 & 0.105 & $1.69 \times 10^{-9}$ \\
  & Truncated Normal  & $[0, \infty)$ & $\mu = 54.59,\quad \sigma = 19.22$ & 292.17 & 122.50 & 0.063 & $1.01 \times 10^{-3}$ \\
\midrule
\multicolumn{8}{l}{\textbf{Regime II Parameters}} \\
\addlinespace[0.5ex]
$-\Delta\Omega_\text{s}/\Omega_\text{s}$
  & Log-Normal        & $(0, \infty)$ & $\mu_{\ln} = -4.205,\quad \sigma_{\ln} = 0.5149$ & 0.00 & 0.00 & 0.045 & $4.78 \times 10^{-2}$ \\
  & Exponential       & $[1.50 \times 10^{-2}, 5.00 \times 10^{-2}]$ & $\tau = 8.176 \times 10^{-3}$ & N/A & 9.95 & 0.075 & $7.45 \times 10^{-5}$ \\
  & Truncated Normal  & $[0, \infty)$ & $\mu = 0.01695,\quad \sigma = 0.008532$ & 282.53 & 50.21 & 0.049 & $2.63 \times 10^{-2}$ \\
  & Power Law         & $[1.50 \times 10^{-2}, 5.00 \times 10^{-2}]$ & $\alpha = 3.512$ & N/A & 96.36 & 0.150 & $3.13 \times 10^{-18}$ \\
\addlinespace
$t_{\text{wait}}/\Omega_0^{-1}$
  & Exponential       & $[2.40 \times 10^{2}, 7.50 \times 10^{2}]$ & $\tau = 72.41$ & N/A & 0.00 & 0.033 & $6.90 \times 10^{-1}$ \\
  & Power Law         & $[2.40 \times 10^{2}, 7.50 \times 10^{2}]$ & $\alpha = 5.139$ & N/A & 10.70 & 0.079 & $5.33 \times 10^{-3}$ \\
  & Truncated Normal  & $[0, \infty)$ & $\mu = 189.0,\quad \sigma = 102.7$ & 0.00 & 63.89 & 0.058 & $8.05 \times 10^{-2}$ \\
  & Log-Normal        & $(0, \infty)$ & $\mu_{\ln} = 5.072,\quad \sigma_{\ln} = 0.6276$ & 26.22 & 94.12 & 0.209 & $1.96 \times 10^{-18}$ \\
\addlinespace
$t_{\text{glitch}}/\Omega_0^{-1}$
  & Log-Normal        & $(0, \infty)$ & $\mu_{\ln} = 3.968,\quad \sigma_{\ln} = 0.4272$ & 0.00 & 0.00 & 0.039 & $1.10 \times 10^{-1}$ \\
  & Exponential       & $[5.00 \times 10^{1}, 1.80 \times 10^{2}]$ & $\tau = 25.63$ & N/A & 2.69 & 0.049 & $2.11 \times 10^{-2}$ \\
  & Power Law         & $[5.00 \times 10^{1}, 1.80 \times 10^{2}]$ & $\alpha = 3.660$ & N/A & 74.25 & 0.112 & $1.16 \times 10^{-10}$ \\
  & Truncated Normal  & $[0, \infty)$ & $\mu = 58.00,\quad \sigma = 26.28$ & 483.16 & 107.59 & 0.070 & $2.37 \times 10^{-4}$ \\
\bottomrule
\end{tabular}
\end{table*}

Figure~\ref{fig:glitch-stats-continued} shows the histograms of glitch metrics for the default and regime II parameters excluding initial glitches (see Section~\ref{sec:results-statistics}), and overlays fits of truncated normal, log-normal, power-law and exponential distributions to this data. All distributions are fitted using maximum likelihood estimation \citep{2020SciPy-NMeth} and the normal distribution is estimated before truncation. 
Since the data are modal, it is inappropriate to fit decreasing (i.e. power-law and exponential) distributions to the entire domain. So instead, we restrict their domains to the right hand tails of each histogram. A summary of all key parameters for the fitted distributions is given in Table~\ref{tab:fit-values}, including measures of the goodness of fit and the characteristic values for each distribution (e.g. mean, standard deviation). 

The goodness of fit is evaluated primarily using the Akaike information criterion (AIC), though we also give the Kolmogorov–Smirnov (KS) statistic and corresponding $p$-values. AIC is a measure of the fit of a distribution penalised by its degrees of freedom to account for over-fitting. Specifically, we give the $\Delta\text{AIC}$ here, which measures the difference from the minimum AIC across the distributions considered. $\Delta\text{AIC}_\text{full}$ is evaluated across the whole domain, and as such does not apply to the power law or exponential distributions. $\Delta\text{AIC}_\text{cond}$, KS statistic, and $p$-values are evaluated in the intersection of the global models for each measure. However, the fits of the distributions are still determined by the domains given in Table~\ref{tab:fit-values}, meaning that there may be preferential bias towards the power-law and exponential distributions, which are fitted only from data just in (or just surrounding) that region. 

\begin{figure*}
    \centering
    \includegraphics[width=\linewidth]{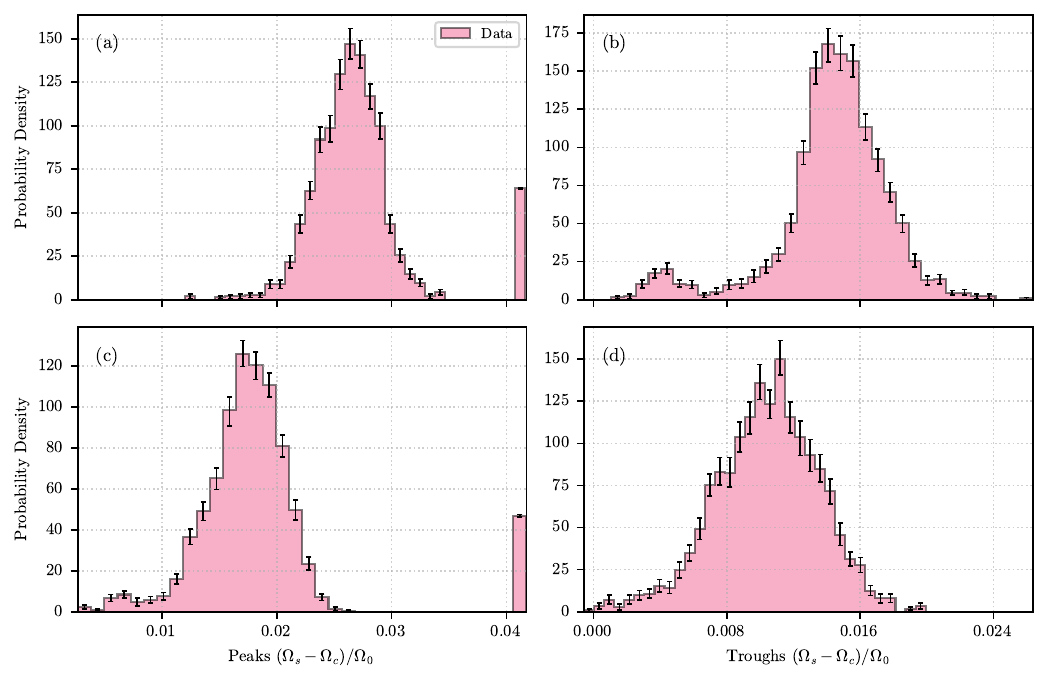}
    \caption{Probability density distributions of the lag $\Omega_\text{s}-\Omega_\text{c}$ at the starts of glitches (peaks) and ends of glitches (troughs) (as determined by the glitch detection method, Section~\ref{sec:glitch-detection}) for the Default parameters (a) (b) and Regime II parameters (c) (d) (see Table~\ref{tab:baseline-parameters}). The rightmost bin, largest lag, in panels (a) and (c) are due to initial glitches.}
    \label{fig:stats-lag}
\end{figure*}

Additionally, Figure~\ref{fig:stats-lag} shows the distributions of the lag,
$\Omega_\text{s}-\Omega_\text{c}$,
at the starts and ends of glitches, for the default parameters and representative regime II parameters (see Table~\ref{tab:baseline-parameters}). This can be thought of as a histogram of the peaks and troughs of Figure~\ref{fig:stochasticity}, if Figure~\ref{fig:stochasticity}: 1) showed all $100$ simulations for each parameter set, and 2) neglected the small oscillations immediately post-glitch. We choose to use our glitch detection method (Section~\ref{sec:glitch-detection}) to determine the `peaks' and `troughs' for consistency with the rest of our statistics.

It can be seen from Figure~\ref{fig:stats-lag} that the spreads of the distributions of peaks and troughs are similar within each parameter set, i.e Figures~\ref{fig:stats-lag}(a) and (b) have similar spread, as do Figures~\ref{fig:stats-lag}(c) and (d). Since predictable events produce $\delta$-functions in these plots, depending on the type of predictability (see our Section~\ref{sec:results-statistics}, \cite{antonelli_insights_2022, Shimazaki_Nakata_GRL_1980}), we infer that the glitches in this work are neither time nor slip predictable.

\section{Energy Evolution Equation} \label{app:energy}
In the spinning down frame, the crust is at rest and the superfluid has velocity $\mathbfit{v}$.
The energy of our model is therefore
\begin{equation} \label{eq:total-energy}
    E = \frac{\rho_\text{s}}{2}\int_{r<R} \mathrm{d}^2 \mathbfit r\, \mathbfit v^2 ,
\end{equation}
where the integral is taken over the whole domain.
We can express the velocity in this frame as $\mathbfit{v} = \nabla\times(\Psi\mathbfit{e}_z)$,
where $\Psi$ is related to the streamfunction $\psi$ and the crust angular velocity $\Omega_\text{c}$ in the non-rotating frame:
\begin{equation}
  \Psi = \psi + \tfrac{1}{2}\Omega_\text{c}(r^2-R^2).
\end{equation}
The evolution of $E$ can then be calculated by integrating by parts and applying Stokes' theorem:
\begin{align}
  \frac{\mathrm{d}E}{\mathrm{d}t}
  &=
  \rho_\text{s}\int_{r<R}\frac{\partial\mathbfit{v}}{\partial t}\cdot\nabla\times(\Psi\mathbfit{e}_z) 
  \nonumber \\
  &= - \rho_\text{s}\oint_{r=R}\Psi\frac{\partial\mathbfit{v}}{\partial t}\cdot\mathrm{d}\boldsymbol{\ell}
  + \rho_\text{s}\int_{r<R}\Psi\frac{\partial}{\partial t}(\omega - 2\Omega_\text{c}),
  \label{eq:energy-eq-psi-omega-split}
\end{align}
where the line integral is in the anti-clockwise direction.
The boundary condition $\psi=0$ at $r=R$ implies also that $\Psi=0$, and so this line integral vanishes.
To evaluate the remaining integral, we
add equations~\eqref{eqn:pinned-continuity} and \eqref{eqn:free-continuity} to give
\begin{equation}
    \frac{\partial \omega}{\partial t}
    = 
    \mathcal{D}_\text{pin} \nabla^2\omega_\text{pin}
    +
    \mathcal{D}_\text{free}\nabla^2 \omega_\text{free}
    - \nabla\cdot(\mathbfit v \omega_\text{free}), \label{eq:combined-continuity}
\end{equation}
which when substituted into equation~\eqref{eq:energy-eq-psi-omega-split} gives
\begin{equation} \label{eq:energy-eq-psi-omega-split-full}
\begin{split}
    \frac{\mathrm dE}{\mathrm d t} = \rho_s\int_{r<R}\mathrm d^2 \mathbfit r \;
        \Psi
        \big(
        \mathcal{D}_\text{pin} \nabla^2\omega_\text{pin}
        &+
        \mathcal{D}_\text{free}\nabla^2 \omega_\text{free}
        \\&- \nabla\cdot(\mathbfit v \omega_\text{free})-2\dot\Omega
        \big).
\end{split}
\end{equation}
We now integrate the right-hand side by parts, using the divergence theorem,
and apply the result $\nabla^2\Psi = 2\Omega_\text{c}-\omega$,
as well as the definition of $\Omega_\text{s}$ from equation~\eqref{eq:Omega_s-psi},
to eventually show that

\begin{equation}
\begin{split}
    \frac{\mathrm d E}{\mathrm d t}
    =
    &-\rho_\text{s}
    \Bigg[
    \int \mathrm d^2\mathbfit r\; 
    \big(\omega-2\Omega_\text{c}\big)\big(\mathcal{D}_\text{pin}\omega_\text{pin}+\mathcal{D}_\text{free}\omega_\text{free}\big)
    \Bigg]
    \\
    &
    +
    \rho_\text{s}
    \oint \mathrm dl\;
    \big(\mathcal D_\text{pin} \omega_\text{pin} + \mathcal D_\text{free}\omega_\text{free}\big) v_{\varphi}
    \\&
    -\frac{\pi R^4\rho_\text{s}\dot\Omega}{2}
    \big(
    \Omega_\text{s}
    -\Omega_\text{c}
    \big), \label{eq:energy-equation-no-bc}
\end{split}
\end{equation}
where $v_\varphi = - \partial\Psi/\partial r$ is the azimuthal component of $\mathbfit v$.
We note that we have not yet assumed any particular boundary conditions for $\omega_\text{free}$ or $\omega_\text{pin}$.
We have verified that equation~\eqref{eq:energy-equation-no-bc} is satisfied to high accuracy in our simulations.

Provided that the superfluid rotates faster than the crust, we expect $\Omega_\text{s} > \Omega_\text{c}$, $\omega > 2\Omega_\text{c}$ and $v_\varphi > 0$.
Therefore the domain integral in equation~\eqref{eq:energy-equation-no-bc} will be negative, the boundary integral will be positive,
and the final term will be positive.
This means that the spin down of the crust acts as a source of energy for the superfluid (in the frame that rotates with the crust),
and on sufficiently long time-scales we expect this to be balanced by energy dissipation arising from vorticity diffusion.
(We note that the domain integral in equation~\eqref{eq:energy-equation-no-bc} is generally larger in magnitude than the boundary integral.
Indeed, if we use the boundary condition $\omega_\text{free}=0$ then the boundary integral vanishes as $\mathcal D_\text{pin}\to0$.)
However, if the model somehow reaches in a state in which the superfluid rotates \emph{slower} than the crust,
then the sign of the terms in equation~\eqref{eq:energy-equation-no-bc} reverses, so the diffusion of vorticity can potentially act as a source of energy, which is not physical.
As described in Section~\ref{sec:results-astro-scale},
when we change the boundary condition to equation~\eqref{eq:energy-preserving-boundary-condition} this situation does not arise.



\bsp	
\label{lastpage}
\end{document}